\documentclass[aps,pra,10pt,twocolumn,superscriptaddress,nolongbibliography]{revtex4-2}
\usepackage[utf8]{inputenc}
\usepackage[T1]{fontenc}
\usepackage{amsmath,amssymb}
\usepackage{graphicx}
\usepackage{booktabs}
\usepackage{hyperref}

\newcommand\Appendix{Appendix}

\newcommand{\den}{n}
\newcommand{\denmat}{n}

\newcommand{\hb}[1]{\hat{\mathbf{#1}}}
\newcommand{\dd}{\mathrm{d}}

\newcommand{\tr}{\mathop{\mathrm{tr}}}

\begin{document}
\title{Exact natural orbitals and occupations of He, H$_2$ and HeH$^+$\\
from Hylleraas-like wave functions}
\author{Valerio Olevano}
\affiliation{CNRS, Institut N\'eel, 38000 Grenoble, France.}
\affiliation{European Theoretical Spectroscopy Facility (ETSF)}
\author{Paolo E. Trevisanutto}
\affiliation{ Scientific Computing Department, Science \& Technology Facilities Council, Daresbury Laboratory, Warrington, WA4 4AD, United Kingdom}
\affiliation{European Theoretical Spectroscopy Facility (ETSF)}
\date{\today}

\begin{abstract}
The density matrix provides a compact description of correlated systems as an alternative to the complex many-body wave function.
It admits an exact representation in terms of single-particle natural orbitals and occupations.
Starting from Hylleraas-like wave functions, we obtain numerically exact natural orbitals and occupations for the He atom and the H$_2$ and HeH$^+$ dimers.
We show that the natural representation has superior convergence.
Natural orbitals are very different from independent-particle wave functions, \textit{i.e.}\ hydrogenoid orbitals.
Our findings may foster new developments, in particular within reduced density-matrix functional theory (RDMFT).
\end{abstract}

\maketitle

The many-body problem is one of the fundamental challenges of physics and chemistry \cite{RingSchuck,MartinReiningCeperley,HelgakerJorgensenOlsen}.
The exact solution of the Schr\"odinger equation is in general unvailable for systems of many interacting particles.
Hartree-Fock (HF) mean-field theory provides an approximated solution, accounting classical Hartree interaction and fermion exchange, but missing particle correlation.
This correlation is at the heart of many key phenomena. 
Its accurate treatment remains an outstanding challenge.

Several complementary strategies have been developed to describe correlations.
Quantum Monte Carlo (QMC) \cite{Needs10} and quantum chemistry \cite{HelgakerJorgensenOlsen} approaches directly deal with the many-body wave function $\Psi(\mathbf{r}_1,\dots,\mathbf{r}_N)$.
Dynamical mean-field theory (DMFT) \cite{GeorgesRozemberg96} or the $GW$ approximation \cite{Hedin65} to the self-energy, rely on more compact Green's functions $G(\mathbf{r}t,\mathbf{r}'t')$ rather than on $\Psi$.
By far the most widely used approach, however,
is density-functional theory (DFT) \cite{HohenbergKohn64,KohnSham65} which relies on the simplest density $\den(\mathbf{r})$.
Despite its success, DFT has limits.
It is in principle exact for ground state observables, but excitations and spectroscopy are outside its scope.

Reduced density-matrix functional theory (RDMFT) \cite{Gilbert75,Muller84, PernalGiesbertz16} offers
a promising alternative.
It relies on the one-particle density matrix (DM)
$\denmat(\mathbf{r},\mathbf{r}') = N \int \dd\mathbf{r}_2 \ldots \dd\mathbf{r}_N \, \Psi(\mathbf{r},\mathbf{r}_2,\dots,\mathbf{r}_N) \Psi^*(\mathbf{r}',\mathbf{r}_2,\dots,\mathbf{r}_N)$ \cite{Lowdin55}, simpler than the Green's function and yet allowing access to observables unavailable to DFT.
For instance, its Fourier transform is the momentum distribution $n(\mathbf{p}) = \int \dd\mathbf{r} \dd\mathbf{r}'\, e^{-i\mathbf{p} (\mathbf{r}-\mathbf{r}')} \denmat(\mathbf{r},\mathbf{r}')$, whose jump at the Fermi level provides the quasiparticle renormalization factor $Z_F$ \cite{HuotariOlevano10}, a many-body quantity far away from the scope of DFT.
The cost to pay is dealing with a quantity less simple and intuitive than ordinary density.
Nevertheless, since  $\denmat(\mathbf{r}_1,\mathbf{r}_2) = \denmat^*(\mathbf{r}_2,\mathbf{r}_1)$ is Hermitian, it can be diagonalized and represented in terms of its orthonormal eigenvectors $\chi_k(\mathbf{r})$ (dubbed \textit{natural orbitals}, NOs) and eigenvalues $n_k$ (the \textit{occupations}) \cite{Lowdin55,Coleman63},
\begin{equation}
  \denmat(\mathbf{r}_1,\mathbf{r}_2) = \sum_k n_k \chi_k(\mathbf{r}_1) \chi^*_k(\mathbf{r}_2)
  ,
\label{dm}
\end{equation}
with all $n_k \geq 0$ because the DM is po\-si\-ti\-ve-se\-mi\-de\-fi\-ni\-te.
Departure from integer $n_k = 0, 1$ quantifies correlations.
This representation is exact and allows to recover, out of the complex many-body problem, a simpler single-particle picture yet with physical meaning, unlike unphysical DFT Kohn-Sham \cite{KohnSham65} or approximated HF orbitals, or even phenomenological Landau quasiparticles.
Correlations reshape independent-particle (IP) or HF into natural orbitals, which therefore are the most physical single-particle representation of many-body correlations. 
NOs not only provide the most compact representation of the DM, and so of all one-particle observables $\bar{o} = \tr[n\hat{o}] = \sum_k n_k \langle \chi_k | \hat{o} | \chi_k \rangle$, but also represent the most rapidly converging basis set \cite{LowdinShull56}, which makes them attractive both conceptually and computationally.

\begin{figure*}[t]
\centering
\includegraphics[width=\textwidth]{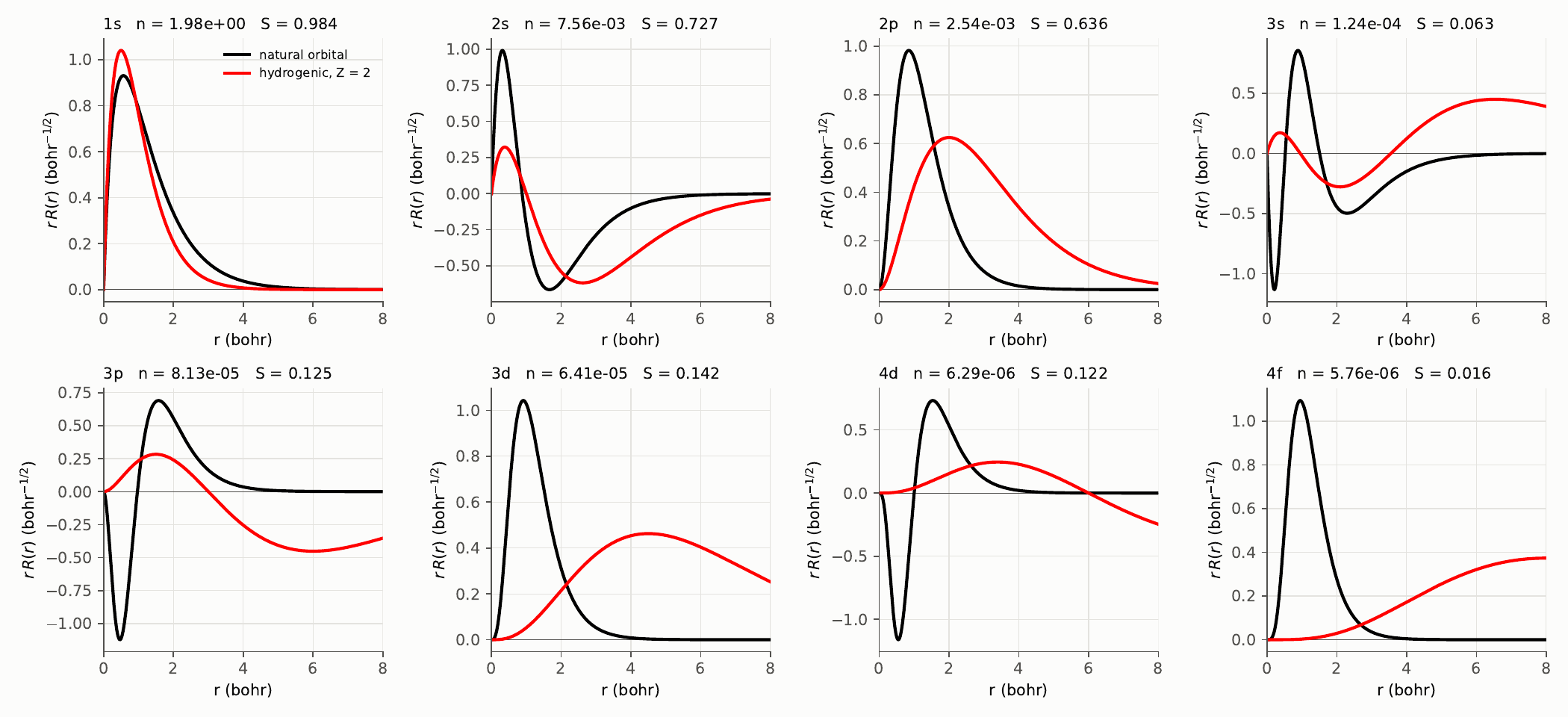}
\caption{Radial functions $rR(r)$ of the natural orbitals of He ($\tilde{R}_{nl}$ black) and of the hydrogenic orbitals with $Z=2$ and the same  $n,l$ ($R^{Z=2}_{nl}$ red).
The range stops at 8 bohr, which cuts the tails of the hydrogenic orbitals with $n\ge3$.}
\label{fig:hehydrad}
\end{figure*}

While highly accurate calculations and experimental measurements of the electron density are available for several real systems, this is not the case for the DM, nor for natural $\chi_k(\mathbf{r})$ and $n_k$.
The purpose of this work is to bridge this gap and provide \textit{exact} natural orbitals and occupations for non-trivial and real systems beyond simple toy models.
This is possible for two-electron atoms and molecules where a \textit{numerically exact solution} of the Schr\"odinger equation is available by the Hylleraas method \cite{Hylleraas29}.
By writing the wave function on well suited coordinates,
in 1929 Hylleraas was able to achieve a 0.02\% accuracy on the He atom ground state energy.
Today this result was improved up to 40 \cite{NakashimaNakatsuji07} and even 45 \cite{Schwartz06,Schwartz06b} decimal digits.
With the same approach \cite{JamesCoolidge33}, an accuracy of 15 digits \cite{Pachucki10} has been achieved on the H$_2$ molecule.

Starting from Hylleraas-like exact solutions for the non-relativistic ground state wave function, we calculate by diagonalization the natural orbitals and occupations of the He atom \cite{hebse,herpa} and of the H$_2$ \cite{LiOlevano17} and HeH$^+$ dimers.
For He we use a 125 terms Hylleraas wave function, providing a ground state energy of $E_0=-2.903\,724\,344$ Ha, exact up to 3.3e-8 Ha \cite{Schwartz06,NakashimaNakatsuji07};
for H$_2$ a 138 terms James--Coolidge (JC) function~\cite{JamesCoolidge33}, providing at $R=1.4$ bohr $E_0=-1.174\,475\,52$~Ha, exact up to 2.0e-7 Ha \cite{Pachucki10};
again a JC function with 671 terms for HeH$^+$, providing $E_0=-2.978\,708\,10$ Ha at $R=1.4632$ bohr, exact up to 2.1e-7 Ha \cite{Pachucki12}.
For a two-electron singlet, the spatial wavefunction, which is symmetric and can be taken real, admits the diagonalized Löwdin--Shull
form~\cite{LowdinShull56}
\begin{equation}
  \Psi(\mathbf{r}_1,\mathbf{r}_2)=\sum_kd_k\,\chi_k(\mathbf{r}_1)\chi_k(\mathbf{r}_2),\qquad n_k=2d_k^2,
  \label{eq:psi}
\end{equation}
that is, both $\Psi$ and the DM have the same (real in this case) eigenfunctions, the NOs $\chi_k(\mathbf{r})$ (cf Eq.~(\ref{dm})), while the eigenvalues $d_k\in [-1,+1]$ are related to the spin-summed occupations $n_k$.
Therefore we can calculate natural orbitals and occupations by direct diagonalization of the wave function, without passing by the DM.
The most intuitive way would be to express $\Psi(\mathbf{r}_1,\mathbf{r}_2) = \sum_{ij} c_{ij} \phi_i(\mathbf{r}_1) \phi_j(\mathbf{r}_2)$ on a basis of single-particle orbitals $\phi_i(\mathbf{r})$, e.g.\ for He the $Z=2$ hydrogen-like Rydberg series $\phi_{nlm}(\mathbf{r}) = R_{nl}^{Z=2}(r) Y_{lm}(\theta,\phi)$ atomic orbitals (AO) (independent-particle wave functions of He$^+$), and diagonalize the matrix of the coefficients $c_{ij}$.
This way cannot provide NOs at the same accuracy of the original Hylleraas wave function.
The latter has important correlation-induced contributions from the continuum \cite{ShullLowdin55}, of more than 1\% \cite{HutchinsonMarsiglio13}, which we found to reflect in a missing occupation of $2 - \sum_k n_k \sim 3 \cdot 10^{-2}$.
Therefore, to provide exact (up to $10^{-6}$) $n_k$ and $\chi_k$, we continue keeping the original Hylleraas-like coordinates and diagonalize on quadrature grids by the Nyström method \cite{Nystrom1930,Atkinson_1997} (see \Appendix).

\begin{table}[b]
\centering
\begin{tabular}{llrrrr}\toprule
NO & $n_k$ & $S(Z=2)$ & $\langle r\rangle_{\rm NO}/\langle r\rangle_{Z=2}$ & $Z_{\rm opt}$ & $S(Z_{\rm opt})$\\\midrule
$1s$ & 1.984\,000 & 0.984 & 1.237 & 1.62 & 0.999\\
$2s$ & $7.560 \cdot 10^{-3}$ & 0.727 & 0.439 & 2.92 & 0.873\\
$2p$ & $2.538 \cdot 10^{-3}$ & 0.636 & 0.422 & 4.74 & 0.999\\
$3s$ & $1.239 \cdot 10^{-4}$ & 0.063 & 0.187 & 5.07 & 0.762\\
$3p$ & $8.13 \cdot 10^{-5}$ & 0.126 & 0.178 & 7.06 & 0.877\\
$3d$ & $6.41 \cdot 10^{-5}$ & 0.142 & 0.205 & 9.74 & 0.999\\
$4s$ & $7.85 \cdot 10^{-6}$ & 0.044 & 0.102 & 8.18 & 0.708\\
$4p$ & $6.52 \cdot 10^{-6}$ & 0.005 & 0.098 & 10.73 & 0.814\\
$4d$ & $6.29 \cdot 10^{-6}$ & 0.122 & 0.105 & 12.97 & 0.905\\
$4f$ & $5.76 \cdot 10^{-6}$ & 0.016 & 0.121 & 16.57 & 0.999\\
\bottomrule
\end{tabular}
\caption{Natural orbitals of He compared with hydrogenic orbitals with the same $nl$: occupation
$n_k$, radial overlap $S$ at $Z=2$, ratio of the mean radii, and the charge $Z_{\rm opt}$ that
maximizes $|S|$ with the resulting overlap.}
\label{tab:hehyd}
\end{table}

\begin{figure*}[t]
\centering
\includegraphics[width=\textwidth]{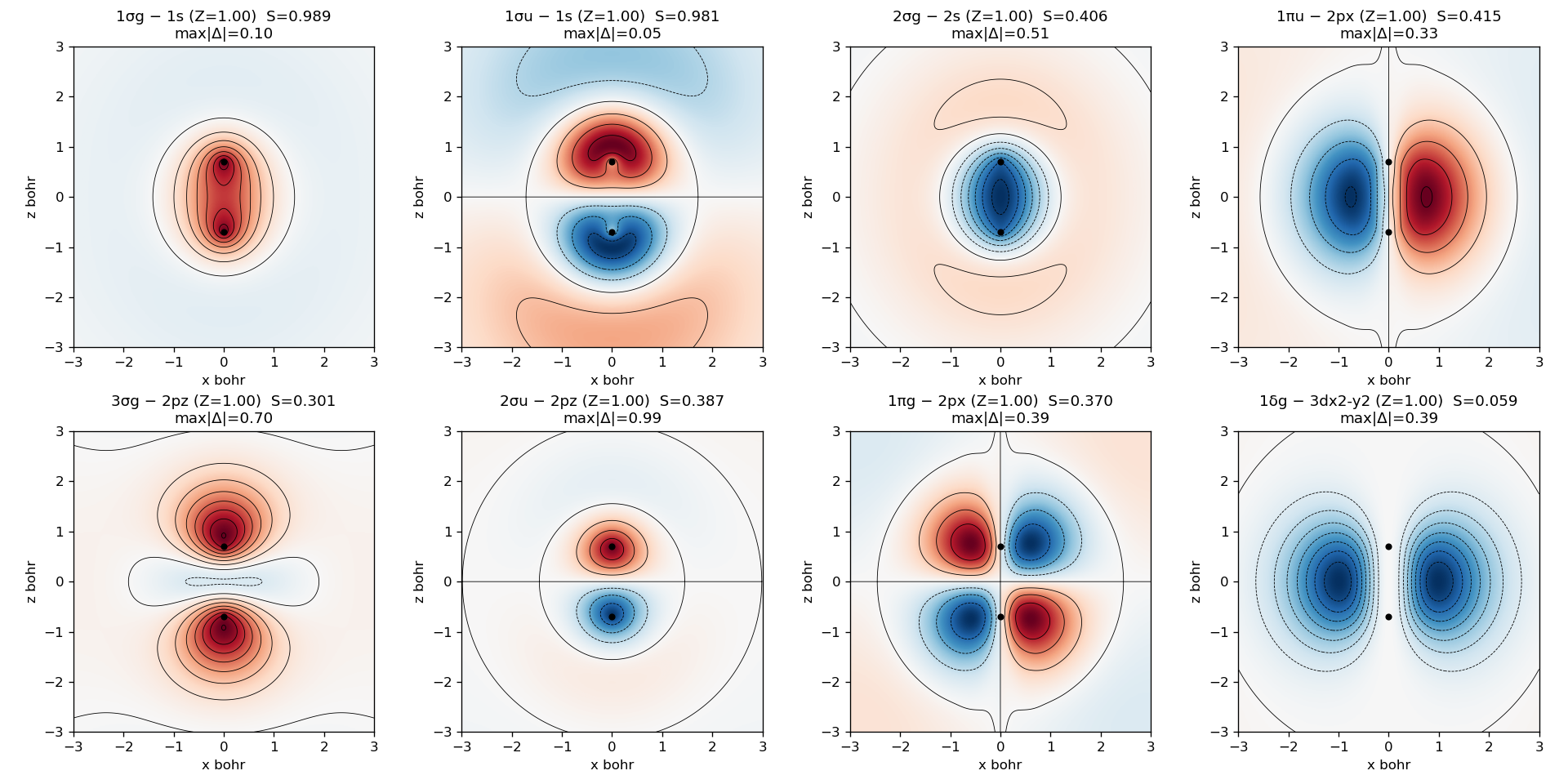}
\caption{$x$--$z$ plane difference between the H$_2$ natural orbitals and LCAO combinations of $Z=1$ hydrogenic orbitals on the two protons $R=1.4$ bohr distant.
In each panel the color scale is normalized separately up to the indicated maximum $|\Delta|$.}
\label{fig:h2hydz1}
\end{figure*}

In \textbf{\textit{Helium}} and any other atom, the NOs can be factorized $\chi_{nlm}(\mathbf r)=\tilde{R}_{nl}(r)\,Y_{lm}(\theta,\varphi)$ on spherical harmonics $Y_{lm}$ and a radial part $\tilde{R}_{nl}(r)$ which is different from the hydrogenic
$R^Z_{nl}(r)=[(2Z/n)^3 (n-l-1)! / 2n\,(n+l)!]^{1/2} e^{-\rho/2}\rho^{l}L^{2l+1}_{n-l-1}(\rho)$, with $\rho=2Zr/n$ and $L$ generalized Laguerre polynomials.
In Fig.~\ref{fig:hehydrad} we compare the NO $\tilde{R}_{nl}(r)$ with the AO $R^{Z=2}_{nl}(r)$ at $Z=2$.
To correctly label NOs, $n$ is identified by the number of radial nodes $n=\text{nodes}+l+1$.
The natural occupations $n_k$ are reported in Table~\ref{tab:hehyd} with $k=\{nl\}$ (each $nl$ subshell is $(2l+1)$-fold degenerate on $m$ in the non-relativistic case).
The missing occupation is only $\Delta n = 2 - \sum_k n_k = 6.2 \cdot 10^{-7}$.
As for the sign of $d_k$, only the first $d_{1s_0}>0$ is positive, while all other $d_{nl_0}<0$ are negative, as anticipated by L\"owdin and Shull \cite{LowdinShull56}.
To quantify NO/AO differences, in Table~\ref{tab:hehyd} we report the ratio of their mean radii $\langle r \rangle$, and we also evaluate their overlap defined $S_{nl} = \int \tilde R_{nl}(r)R_{nl}(r)\, r^2 \dd r$.
Since the sign of $\tilde R_{nl}$ is arbitrary, we have chosen it so that $S>0$, although for orbitals with a very small overlap this
sign carries little meaning.
Finally, we let free the charge $Z$ of the hydrogenic orbitals to find the $Z_{\rm opt}$ that, for each NO, maximizes the overlap $|S(Z)|$ (both in Table~\ref{tab:hehyd}).

Several points emerge from Table~\ref{tab:hehyd} and Fig.~\ref{fig:hehydrad}.
The first ``strong'' NO occupation $n_{1s}$ is three orders of magnitude larger than the $n_{2l}$, and the expansion of $\Psi$ on NOs Eq.~(\ref{eq:psi}) has \textit{very fast convergence}, proving the validity of the NO representation.
Fig.~\ref{fig:hehydrad} shows \textit{large differences between NOs and AOs}.
Only the first 1$s$ looks close, but the NO is more diffuse, as shown by their mean radii, and also by $Z_{\rm opt}=1.62 < 2$ which quantifies the screening by the other electron.
All other ``weak'' NOs are much more compact than AOs and occupy the region of the $1s$: $\langle r\rangle$ falls to about one tenth of the hydrogenic value for $n=4$.
At $Z=2$ the overlap is almost zero from $3s$ onwards, so He$^+$ independent-particle orbitals do not describe them.
Nodeless $1s$, $2p$, $3d$ and $4f$ NOs can be very well approximated by hydrogenic $Z_\mathrm{opt}\ne 2$ effective AOs ($S=0.999$), less well ($S \simeq 0.7\sim 0.8$) the rest.

\begin{table}[b]
\centering
\begin{tabular}{rllllll}
\toprule
K & NO & $n_k$ & AO & $S$ & $\Delta E_\mathrm{LS}(K)$ & $\Delta E_\mathrm{FCI}(K)$ \\
\midrule
 1 & $1\sigma_g$ & 1.964\,439 & $1s$ & 0.989 & 41.0 & 41.0 \\
 2 & $1\sigma_u$ & $1.978 \cdot 10^{-2}$ & $1s$ & 0.981 & 22.5 & 22.4 \\
 3 & $2\sigma_g$ & $5.996 \cdot 10^{-3}$ & $2s$ & 0.406 & 15.1 & 15.0 \\
 5 & $1\pi_u$ & $4.238 \cdot 10^{-3}$ & $2p_x$ & 0.415 & 4.56 & 4.46 \\
 6 & $3\sigma_g$ & $1.966 \cdot 10^{-4}$ & $2p_z$ & 0.301 & 4.03 & 3.95 \\
 7 & $2\sigma_u$ & $1.899 \cdot 10^{-4}$ & $2p_z$ & 0.387 & 3.50 & 3.45 \\
 9 & $1\pi_g$ & $1.428 \cdot 10^{-4}$ & $2p_x$ & 0.370 & 2.75 & 2.71 \\
11 & $1\delta_g$ & $8.80 \cdot 10^{-5}$ & $3d_{x^2-y^2}$ & 0.059 & 2.26 & 2.23 \\
13 & $2\pi_u$ & $8.58 \cdot 10^{-5}$ &  &  & 1.70 & 1.68 \\
14 & $4\sigma_g$ & $8.56 \cdot 10^{-5}$ & & & 1.40 & 1.39 \\
43 & $2\delta_u$ & $1.45 \cdot 10^{-6}$ & & & 0.429 & 0.426 \\
98& $10\pi_u$ & $1.28 \cdot 10^{-7}$ & & & 0.182 & 0.181 \\
256 & $16\pi_g$ & $7.72 \cdot 10^{-9}$ & & & 0.102 & 0.100 \\
\bottomrule
\end{tabular}
\caption{Natural orbitals of H$_2$ ($R=1.4$ bohr).
NO index $K$ (including degeneracy $= 2$ for $\lambda>0$), label and occupation $n_k$ (1st, 2nd and 3rd columns);
NO overlap $S$ with the LCAO of $Z=1$ hydrogenic orbitals (4th and 5th columns);
total energy accuracy (mHa) of the L\"owdin-Shull series wrt the exact, $\Delta E_\mathrm{LS}(K) = E_\mathrm{LS}(K) - E_\mathrm{ex}$, and of a FCI reoptimization of the $n_k$ on NO basis,  $\Delta E_\mathrm{FCI}(K) = E_\mathrm{FCI}(K) - E_\mathrm{exact}$ (6th and 7th columns).
}
\label{tab:h2hyd}
\end{table}

\begin{figure*}[t]
\centering
\includegraphics[width=\textwidth]{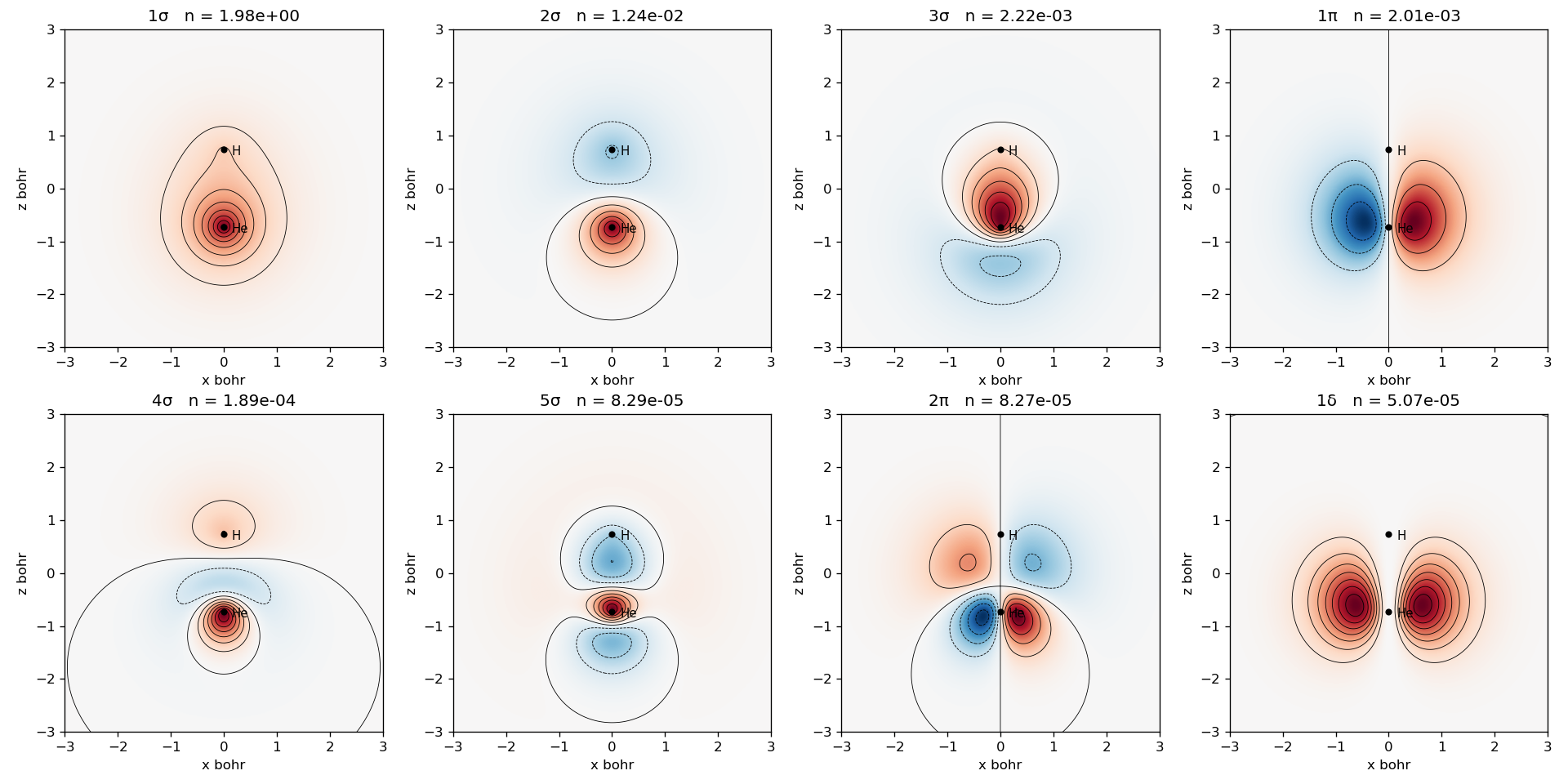}
\caption{First eight natural orbitals of HeH$^+$ in the $x$--$z$ plane (He at $z=-R/2$, H at $z=+R/2$, $R=1.4632$ bohr).
For $\lambda>0$, the $\cos(\lambda\varphi)$ component is shown.
The color scale is normalized separately in each panel.
On the panel titles we also report the occupation numbers $n_k$.}
\label{fig:hehno}
\end{figure*}

In \textbf{\textit{H$_2$}} the NOs have only axial symmetry and the radial comparison is not possible.
Instead of comparing with the IP molecular orbitals of the H$_2^+$ ion, we will better (as explained later) compare NOs with two-center linear combinations of AOs (LCAO) on the two A and B protons \cite{BransdenJoachain},
\[
  \phi^\mathrm{LCAO}_k(\mathbf{r}) = c
  [ \phi^Z_{nlm}(\mathbf{r}-\mathbf{R}_A) \pm \, \phi^Z_{nlm}(\mathbf{r}-\mathbf{R}_B)]
  ,
\]
where $c=1/\sqrt{2(1+I_{AB})}$ is a normalization constant, $\phi^Z_{nlm}$ is a hydrogenic orbital, and the sign $\pm$ is associated to the $g/u$ parity.
In Fig.~\ref{fig:h2hydz1} we plot on the $x$--$z$ plane the NO-LCAO difference $\chi_k(\mathbf{r}) - \phi^\mathrm{LCAO}_k(\mathbf{r})$, with LCAOs built with $Z=1$ hydrogen orbitals.
Their overlap $S$ and the NO occupation $n_k$ are reported in Table~\ref{tab:h2hyd}.
The missing occupation is only $\Delta n = 2 - \sum_k n_k = 8 \cdot 10^{-7}$.

We again remark that the strongest occupation $n_{1\sigma_g}$ is two orders of magnitude larger than the second $n_{1\sigma_u}$ NO, with the rest of the series converging quickly.
Only these two first $1\sigma_g$ and $1\sigma_u$ NOs resemble LCAO true $Z=1$ hydrogenic orbitals with an overlap of $S \simeq 1$.
This has a deep explanation.
Indeed, while like in He the IP orbitals of the H$_2^+$ ion may have little to do with the NOs, this is not the case for the first two $g$ and $u$ LCAO orbitals which in fact are the NOs of the approximated Heitler-London wave function (see \Appendix).
A comparison with LCAO is meaningful, beyond intuitive. 
Nevertheless, the rest of NOs sensibly differ.
They are more compact than LCAO orbitals and occupy the region of $1\sigma_g$.
However, here better approximations can be found within LCAO by playing on both $Z$ and the atomic $nlm$ character.

We also studied the ground state total energy on the NO expansion, $E_\mathrm{LS}(K)$.
In Table~\ref{tab:h2hyd} we can see that it converges less quickly than $n_k$ to the exact value (see $\Delta E_\mathrm{LS}(K) = E_\mathrm{LS}(K) - E_\mathrm{ex}$) because it depends linearly on $d_k = \sqrt{n_k/2}$ in the many-body term.
The L\"owdin-Shull $d_k$ are already almost optimal: reoptimizing them as by a full configuration interaction (FCI) on the same NO basis ($\Delta E_\mathrm{FCI}(K) = E_\mathrm{FCI}(K) - E_\mathrm{ex}$) lowers the energy by at most 0.16~mHa ($K=2$), and by less than $2\,\mu$Ha from $K=72$ on.
With only one orbital, $E(K=1) = -1.133491$~Ha is 0.14 mHa above the HF limit
\cite{LaaksonenSundholm83}: the $1\sigma_g$ is a NO, not the HF orbital.
Nevertheless, the series on NOs is the most rapidly convergent: with $K=98$ NOs the error is already only 0.18~mHa, which would require 210 HF orbitals with a standard FCI on the \textit{d-aug}-cc-pV5Z Gaussian basis \cite{LiOlevano17}.
With $K=256$ NOs it is only 0.10~mHa.

\textbf{\textit{HeH$^+$}} has no inversion symmetry, so the NOs carry no $g/u$ label.
We directly plot the $\chi_k(\mathbf{r})$ NOs in Fig.~\ref{fig:hehno} without striving for any little-meaning comparison with single-particle orbitals.
The strong orbital $1\sigma$ is centered on He, with a tail towards H.
If we measure the weight in the $z<0$ half-space on the He side, $w^\mathrm{He}_k = \int \dd x \dd y \int_{-\infty}^0 \dd z \, \chi^2_k(x,y,z)$ (plain division of space not to be confused with an atomic population), we find $w^\mathrm{He}_{1\sigma} = 0.79$.
The $2\sigma$ NO changes sign between the two nuclei, with a weight of $w^\mathrm{He}_{2\sigma} = 0.45$ on the He side.
It has the largest weak occupation, $n_{2\sigma} = 1.24 \cdot 10^{-2}$.
The $3\sigma$, $1\pi$ and $1\delta$ NOs are localized on the He side, with weights $0.88$, $0.86$ and $0.90$.

In conclusion, we have calculated numerically exact (better than $10^{-6}$) natural orbitals (NO) and occupations $n_k$ of the He atom and of the H$_2$ and HeH$^+$ dimers.
The expansion of the wave function on the NO basis is the most rapid convergent.
NOs have little resemblance with independent-particle atomic orbitals (AO).
Nevertheless, by optimizing the charge $Z$ to maximize the NO-AO overlap, it is possible to provide effective approximations of NOs.
On the other hand, the first two $1\sigma_g$ and $1\sigma_u$ exact NOs of H$_2$ are very close to the \textit{gerade} and \textit{ungerade} LCAO orbitals since the latter are in fact the NOs of the Heitler-London wave function.
Our exact NOs and $n_k$ provide highly accurate reference data for the development and assessment of approximate methods, e.g.\ QMC \cite{PerezGorelov26}, and most notably RDMFT, where exact natural orbitals and occupation numbers are essential benchmarks.

\begin{acknowledgments}
Calculation time has been provided by CIGRID.
We thank Markus H. for useful discussions.
\end{acknowledgments}

\appendix
\section{Methods and calculation details}

\subsection{Exact ground state wave function calculation on Hylleraas-like coordinates}

The first step of our work is a calculation of the (singlet) ground state total energy and wave function of the helium atom, the H$_2$ hydrogen molecule and the HeH$^+$ dimer using an Hylleraas-like numerically exact method.

In numerical analysis, a \textit{numerically exact solution} is defined as a procedure capable of producing 1) a computed value, together with 2) a rigorous error bound such that the exact result is guaranteed with 100\% certitude to lie within the corresponding interval, and 3) such that this error bound can, in principle, be reduced arbitrarily by increasing the computational effort.
This coincides also with the notion of rigorously validated computation, as developed, for instance, in the framework of validated numerics and interval analysis \cite{Tucker,Weihrauch}.
The Hylleraas method conforms to such a definition, as it can be checked \cite{NakashimaNakatsuji07,Schwartz06,Schwartz06b}.

The description of the Hylleraas-like method to calculate the numerically exact wave function can be found in the literature
\cite{Hylleraas29,JamesCoolidge33,HutchinsonMarsiglio13,CarvalhoBraga17}.
Here we only report the parameters and the coordinate scheme chosen for the systems we have studied.

\subsubsection{Helium atom}

Since our purpose was not to break accuracy records, for the helium atom we use the standard method \cite{Hylleraas29} with a wave function in the form of a power series on the Hylleraas coordinates $s = r_1 + r_2$, $t = r_1 - r_2$, and (the most important to get the exact result correctly catching correlations) $u = r_{12} = |\mathbf{r}_1 - \mathbf{r}_2|$, 
\[
  \Psi(s,u,t) = e^{- k s / 2} \sum_{abc} \psi_{abc} s^a u^b t^c
  ,
\]
singling out just only the nuclear exponential cusp $e^{-k s/2}$ but without more refined factors such as the electron coalescence logarithmic factor \cite{FrankowskiPekeris66}.
The coefficients $\psi_{abc}$ must obey relations implied by the symmetry of the state, e.g.\ for a symmetric singlet $c$ must be even, $\psi_{abc} = 0, \, \forall c \, \textrm{odd}$.
Our series is up to the order $a+b+c \leq \omega$, and we have taken $\omega=9$ equivalent to 125 terms, providing a ground state total energy of $E_0 = -2.903\,724\,344$~Ha with an absolute error of $3.3  \cdot  10^{-8}$ Ha \cite{NakashimaNakatsuji07,Schwartz06,Schwartz06b} (relative error $10^{-8}$).
Notice that we restricted to $a,b,c \geq 0$ positive powers of Hylleraas coordinates.
A formal exact solution \cite{BartlettDunn39,Withers84}, allowing unlimited accuracy, would require to include also negative powers, towards Kinoshita coordinates \cite{Kinoshita57}, or also to switch to Fock coordinates \cite{Withers84}.

\subsubsection{H$_2$ and HeH$^+$ dimers}

For H$_2$ and the HeH$^+$ dimers we assume the notation by which $r_{iI} = |\mathbf{r}_i - \mathbf{R}_I|$ is the distance of the electron $i=1,2$ from the nuclei $I=A, B$.
In the Hylleraas-like James-Coolidge method \cite{JamesCoolidge33}, we introduce elliptic confocal coordinates $\xi_1 = (r_{1A} + r_{1B}) / R$ , $\xi_2 = (r_{2A} + r_{2B}) / R$, $\eta_1 = (r_{1A} - r_{1B}) / R$, $\eta_2 = (r_{2A} - r_{2B}) / R$, defined in the range $\xi \in [1,\infty)$ and $\eta \in [-1,1]$, plus again the electron distance $\rho = 2 r_{12} / R$ in the range $\rho \in [0,\infty)$, the most important for correlations.
The James-Coolidge exact solution has an orbital wave function of the form,
\[
  \Psi = e^{-\alpha(\xi_1 + \xi_2)} \sum_{mjnkp} \psi_{mjnkp} \xi_1^m \eta_1^j \xi_2^n \eta_2^k \rho^p
  .
\]
where again the coefficients $\psi_{mjnkp}$ must obey relations implied by the symmetry of the state, e.g.\ $j+k$ even/odd for \textit{gerade}/\textit{ungerade} parity, etc.
The level of accuracy is determined by the order of the polynomial, the maximum power $\omega \geq m+j+n+k+p$ on James-Coolidge (JC) coordinates.
For H$_2$ we used a JC wave function at $\omega=6$ with 138 terms, providing at $R = 1.4$~bohr proton distance a ground state energy of $E_0 = -1.17447552$~Ha, exact up to $2.0  \cdot  10^{-7}$~Ha \cite{Pachucki10} ($1.7 \cdot 10^{-7}$ relative error).
For HeH$^+$ we used a JC wave function at $\omega=8$ with 671 terms, providing at nuclei distance $R=1.4632$ bohr $E_0=-2.97870810$ Ha, exact up to $2.1 \cdot 10^{-7}$~Ha \cite{Pachucki12}, better than the first HeH$^+$ calculations \cite{Wolniewicz65,KolosPeek76,BishopCheung79}, but without any ambition to improve more recent and accurate results \cite{CencekKomasaRychlewski95,Pachucki12}.

\begin{table*}[t]
\begin{tabular}{rl|ll|ll|ll|ll|ll}
\toprule
& & \multicolumn{2}{c|}{$n\leq 2$} & \multicolumn{2}{c|}{$n\leq 3$} & \multicolumn{2}{c|}{$n\leq 4$} & \multicolumn{2}{c|}{$n\leq 5$} & \multicolumn{2}{c}{$n\leq 6$} \\
M & $nl$ & $n_k$ & $2-\sum_k n_k$ & $n_k$ & $2-\sum_k n_k$ & $n_k$ & $2-\sum_k n_k$ & $n_k$ & $2-\sum_k n_k$ & $n_k$ & $2-\sum_k n_k$ \\
\midrule
0 & $1s$ & $ 1.943 $ & $ 5.75 \cdot 10^{-2} $ & $ 1.953 $ & $ 4.69 \cdot 10^{-2} $ & $ 1.957 $ & $ 4.35 \cdot 10^{-2} $ & $ 1.958 $ & $ 4.19 \cdot 10^{-2} $ & $ 1.959 $ & $ 4.11 \cdot 10^{-2}$ \\
1 & $2s$ & $ 2.83 \cdot 10^{-3} $ & $ 5.47 \cdot 10^{-2} $ & $ 3.71 \cdot 10^{-3} $ & $ 4.32 \cdot 10^{-2} $ & $ 4.03 \cdot 10^{-3} $ & $ 3.95 \cdot 10^{-2} $ & $ 4.19 \cdot 10^{-3} $ & $ 3.78 \cdot 10^{-2} $ & $ 4.28 \cdot 10^{-3} $ & $ 3.68 \cdot 10^{-2}$ \\
2 & $2p$ & $ 6.77 \cdot 10^{-4} $ & $ 5.26 \cdot 10^{-2} $ & $ 9.37 \cdot 10^{-4} $ & $ 4.04 \cdot 10^{-2} $ & $ 1.04 \cdot 10^{-3} $ & $ 3.63 \cdot 10^{-2} $ & $ 1.09 \cdot 10^{-3} $ & $ 3.45 \cdot 10^{-2} $ & $ 1.12 \cdot 10^{-3} $ & $ 3.35 \cdot 10^{-2}$ \\
3 & $3s$ &  &  & $ 5.82 \cdot 10^{-8} $ & $ 4.04 \cdot 10^{-2} $ & $ 1.27 \cdot 10^{-7} $ & $ 3.63 \cdot 10^{-2} $ & $ 1.74 \cdot 10^{-7} $ & $ 3.45 \cdot 10^{-2} $ & $ 2.06 \cdot 10^{-7} $ & $ 3.35 \cdot 10^{-2}$ \\
4 & $3p$ &  &  & $ 1.47 \cdot 10^{-8} $ & $ 4.04 \cdot 10^{-2} $ & $ 3.41 \cdot 10^{-8} $ & $ 3.63 \cdot 10^{-2} $ & $ 4.81 \cdot 10^{-8} $ & $ 3.45 \cdot 10^{-2} $ & $ 5.77 \cdot 10^{-8} $ & $ 3.35 \cdot 10^{-2}$ \\
5 & $3d$ &  &  & $ 4.56 \cdot 10^{-9} $ & $ 4.04 \cdot 10^{-2} $ & $ 1.08 \cdot 10^{-8} $ & $ 3.63 \cdot 10^{-2} $ & $ 1.55 \cdot 10^{-8} $ & $ 3.45 \cdot 10^{-2} $ & $ 1.88 \cdot 10^{-8} $ & $ 3.35 \cdot 10^{-2}$ \\
6 & $4s$ &  &  &  &  & $ 3.96 \cdot 10^{-12} $ & $ 3.63 \cdot 10^{-2} $ & $ 1.24 \cdot 10^{-11} $ & $ 3.45 \cdot 10^{-2} $ & $ 2.08 \cdot 10^{-11} $ & $ 3.35 \cdot 10^{-2}$ \\
7 & $4p$ &  &  &  &  & $ 7.49 \cdot 10^{-14} $ & $ 3.63 \cdot 10^{-2} $ & $ 1.63 \cdot 10^{-13} $ & $ 3.45 \cdot 10^{-2} $ & $ 2.66 \cdot 10^{-13} $ & $ 3.35 \cdot 10^{-2}$ \\
8 & $4d$ &  &  &  &  & $ 2.26 \cdot 10^{-15} $ & $ 3.63 \cdot 10^{-2} $ & $ 9.26 \cdot 10^{-15} $ & $ 3.45 \cdot 10^{-2} $ & $ 1.89 \cdot 10^{-14} $ & $ 3.35 \cdot 10^{-2}$ \\
9 & $4f$ &  &  &  &  & $ 1.81 \cdot 10^{-15} $ & $ 3.63 \cdot 10^{-2} $ & $ 7.50 \cdot 10^{-15} $ & $ 3.45 \cdot 10^{-2} $ & $ 1.42 \cdot 10^{-14} $ & $ 3.35 \cdot 10^{-2}$ \\
10 & $5s$ &  &  &  &  &  &  & $ 2.33 \cdot 10^{-15} $ & $ 3.45 \cdot 10^{-2} $ & $ 3.92 \cdot 10^{-15} $ & $ 3.35 \cdot 10^{-2}$ \\
11 & $5p$ &  &  &  &  &  &  & $ 1.39 \cdot 10^{-16} $ & $ 3.45 \cdot 10^{-2} $ & $ 5.84 \cdot 10^{-16} $ & $ 3.35 \cdot 10^{-2}$ \\
12 & $5d$ &  &  &  &  &  &  & $ 3.32 \cdot 10^{-18} $ & $ 3.45 \cdot 10^{-2} $ & $ 4.25 \cdot 10^{-17} $ & $ 3.35 \cdot 10^{-2}$ \\
13 & $5f$ &  &  &  &  &  &  & $ 3.81 \cdot 10^{-19} $ & $ 3.45 \cdot 10^{-2} $ & $ 5.62 \cdot 10^{-18} $ & $ 3.35 \cdot 10^{-2}$ \\
14 & $5g$ &  &  &  &  &  &  & $ 1.86 \cdot 10^{-20} $ & $ 3.45 \cdot 10^{-2} $ & $ 1.74 \cdot 10^{-18} $ & $ 3.35 \cdot 10^{-2}$ \\
15 & $6s$ &  &  &  &  &  &  &  &  & $ 5.24 \cdot 10^{-21} $ & $ 3.35 \cdot 10^{-2}$ \\
16 & $6p$ &  &  &  &  &  &  &  &  & $ 2.59 \cdot 10^{-21} $ & $ 3.35 \cdot 10^{-2}$ \\
17 & $6d$ &  &  &  &  &  &  &  &  & $ 1.32 \cdot 10^{-21} $ & $ 3.35 \cdot 10^{-2}$ \\
18 & $6f$ &  &  &  &  &  &  &  &  & $ 2.40 \cdot 10^{-22} $ & $ 3.35 \cdot 10^{-2}$ \\
19 & $6g$ &  &  &  &  &  &  &  &  & $ 1.24 \cdot 10^{-24} $ & $ 3.35 \cdot 10^{-2}$ \\
20 & $6h$ &  &  &  &  &  &  &  &  & $ 9.80 \cdot 10^{-28} $ & $ 3.35 \cdot 10^{-2}$ \\
\bottomrule
\end{tabular}
\caption{Helium atom natural occupations $n_k$ and missing occupation $\Delta n = 2 - \sum_{nl}^M (2l+1) n_{nl}$ calculated diagonalizing the matrix of the coefficients $c_{ij}$ of the Hylleraas wave function $\Psi(\mathbf{r}_1,\mathbf{r}_2) = \sum_{ij} c_{ij} \phi_i(\mathbf{r}_1) \phi_j(\mathbf{r}_2)$ projected on $Z=2$ hydrogen-like single particle orbitals $\phi_{nlm}(\mathbf{r}) = R_{nl}^{Z=2}(r) Y_{lm}(\theta,\phi)$.
The occupations $n_k$ quickly converge, but to a biased result, as indicated by the large missing occupation, at best $\Delta n = 3.35 \cdot 10^{-2}$.
The missing $\Delta n > 3\%$ occupation is associated to the contribution of the continuum states which is missed by the expansion over the discrete hydrogen-like states $\phi_{nlm}(\mathbf{r})$.
Within this method for the first strong occupation number we get $n_{1s} = 1.959$ against the exact $n_{1s} = 1.984$, with an error of 1.3\%.
}
\label{wrongn}
\end{table*}

\subsection{Natural orbitals by Nystr\"om quadrature}

The singlet (symmetric) spatial wave function of a two electron system can be written in the diagonal L\"owdin-Shull form
\[
  \Psi(\mathbf{r}_1,\mathbf{r}_2) = \sum_k d_k \chi_k(\mathbf{r}_1) \chi_k(\mathbf{r}_2)
\]
where the $\chi_k(\mathbf{r})$ are the natural orbitals which also diagonalize the density matrix $n(\mathbf{r},\mathbf{r}')$, while the spin-summed natural occupations can be calculated as $n_k=2d_k^2$.
The natural orbitals can then be calculated by diagonalizing of the wave function.

Our first attempt was to express the Hylleraas like wave function
\[
  \Psi(\mathbf{r}_1,\mathbf{r}_2) = \sum_{ij} c_{ij} \phi_i(\mathbf{r}_1) \phi_j(\mathbf{r}_2)
\]
on a basis of the single-particle orbitals $\phi_i(\mathbf{r})$, e.g.\ for He the $Z=2$ hydrogen-like Rydberg series $\phi_{nlm}(\mathbf{r}) = R_{nl}^{Z=2}(r) Y_{lm}(\theta,\phi)$ atomic orbitals (AO), coincident with the independent-particle wave functions of He$^+$), and diagonalize the matrix of the coefficients $c_{ij}$.
Though not wrong, this way cannot provide NOs at the same level of accuracy of the original Hylleraas wave function.
The latter has important correlation-induced contributions from the continuum \cite{ShullLowdin55}, evaluated to more than 1\% \cite{HutchinsonMarsiglio13}, which would be lost using such representations.
On the natural orbitals, this loss can be evaluated from the missing occupation $\Delta n = 2 - \sum_k n_k$ which we have checked to be not lower than 3\% using this scheme (see Table~\ref{wrongn}).
The discrete hydrogenic orbitals do not constitute a complete basis set.
The continuum part of the eigenvector spectrum is missing and the error done neglecting it cannot be lower than 1\%.
Including the full spectrum of continuum states into the present diagonalization problem is not at all easy.

Since the purpose of this work is to provide numerically exact natural orbitals, like the Hylleraas method did for energies and wave functions, we decided to stay as much as possible on Hylleraas-like coordinates, and diagonalize the wave function $\Psi$, seen as the kernel of an integral operator
\[
  \int \dd \mathbf{r}' \Psi(\mathbf{r},\mathbf{r}') \chi_k(\mathbf{r}') = d_k  \chi_k(\mathbf{r})
  ,
\]
by discretizing this integral on grids and performing gaussian quadratures (Nystr\"om method \cite{Nystrom1930,Atkinson_1997}).
The development is different for central symmetry atoms and cylindrical symmetry molecules.

\subsubsection{Spherical symmetry (e.g.\ He)}
\label{sec:he}

For the spherical symmetry in the helium atom, the Hylleraas wavefunction can be expanded in spherical harmonics
\[
  \Psi(\mathbf{r}_1,\mathbf{r}_2) =
    \sum_l K_l(r_1,r_2)\sum_m Y_{lm}(\hb{r}_1) Y^*_{lm}(\hb{r}_2)
  ,
\]
which constitute a partial split into the angular parts of the natural orbitals.
The wave function is diagonal by blocks, each block indexed by the angular momentum quantum number $l$.
To get the L\"owdin-Shull $d_k$ eigenvalues, it is then sufficient to diagonalize each block $K_l(r_1,r_2)$ in its eigenvalues $d_{nl}$, each one $2l+1$-fold degenerate in the magnetic quantum number $m$.

The spherical harmonics $Y_{lm}$ can be rewritten in terms of Legendre polynomials $P_l(x)$,
\[
  \Psi(\mathbf{r}_1,\mathbf{r}_2) =
    \sum_l K_l(r_1,r_2) \frac{2l+1}{4\pi} P_l(\cos \theta_{12})
  ,
\]
where $\theta_{12} = \arccos (\hb{r}_1 \cdot \hb{r}_2)$ is the angle made by the electron coordinates with the origin/nuclei.
Since Legendre polynomials are orthogonal,
\[
  \int \dd x P_l(x) P_{l'}(x) = \frac{2}{2l+1} \delta_{ll'}
  ,
\]
we can calculate the expansion coefficients $K_l$ by the integral
\[
 K_l(r_1,r_2) = 2\pi\int_{-1}^{1} \dd \cos\theta_{12} \, \Psi(\mathbf{r}_1,\mathbf{r}_2) P_l(\cos\theta_{12})
 .
\]
With a change of variable $u^2 = r^2_{12} = r_1^2 + r_2^2 - 2 r_1 r_2 \cos \theta_{12}$, $\cos \theta_{12} = (r_1^2 + r_2^2 - u^2)/ (2 r_1 r_2)$ and $\dd \cos \theta_{12} = -u \dd u/(r_1 r_2)$, the integral is rather calculated on the Hylleraas coordinate $u$ where the integrand is polynomial and smooth.
We use a quadrature Gauss-Legendre grid of $n_u$ nodes.

The next step is to diagonalize $K_l$ on a grid on $r$ for each $l$ up to an $l_\mathrm{max}$.
Each eigenfunction $\tilde{R}_{nl}(r)$ of $K_l$ with eigenvalue $d_{nl}$,
\begin{equation}
  \int \dd r' \, K_l(r,r') \tilde{R}_{nl}(r') = d_{nl} \tilde{R}_{nl}(r)
  ,
  \label{eq:KlR}
\end{equation}
will provide a natural orbital $\chi_{nlm}(\mathbf{r}) = \tilde{R}_{nl}(r) Y_{lm}(\hb{r})$ with occupation $n=2d^2$ (each $n_{nl}$ is $2l+1$ degenerate).
So the full 6D problem (or 3D in Hylleraas coordinates) is reduced to a problem of $l_\mathrm{max}$ diagonalizations in a 1D space.
Since the Hylleraas function decays as $e^{-k r/2}$ on both electron radii $r_1, r_2$ (nuclear cusp), it is convenient to use a Gauss-Laguerre quadrature grid  of $n_r$ nodes $r_i = 1+t_i/k$ as the $i$-th root of the Laguerre polynomial $L_{n_r}$ rescaled by $k$, and weights $w_i = w_i^L e^{t_i}/k$.
The eigensystem problem Eq.~(\ref{eq:KlR}) on the discretized grid becomes $\sum_j K(r_i,r_j) w_j \tilde{R}_j = d \tilde{R}_i$.
Since the matrix $Kw$ is not symmetric, we change variable $v_i = \sqrt{w_i} \tilde{R}_i$ towards the symmetric matrix
\[
  M_{ij} = \sqrt{w_i} K(r_i,r_j) \sqrt{w_j}
  ,
\]
so to solve the simpler symmetric eigenvalue problem $M v = d v$.
The eigenvalues are directly the L\"owdin-Shull coefficients $d_k$.
The natural orbitals on the nodes are $\tilde{R}_i = v_i/\sqrt{w_i}$ and the orthonormality of the eigenvectors $\sum_i v_i^2 = 1$ is equivalent to the normalization of the orbitals on the quadrature grid $\sum_i w_i \tilde{R}_i^2 = 1$.
The discretization allows to recast Eq.~(\ref{eq:KlR}) in a matrix-based form, and the Nystr\"om interpolation \cite{Nystrom1930,Atkinson_1997} allows to express the natural orbitals on a finer grid from the Gauss-Laguerre nodes,
\[
  \tilde{R}_{nl}(r) = d^{-1}_{nl} \sum_j K_l(r,r_j) w_j \tilde{R}_{nl}(r_j)
  ,
\]
which is very convenient for any further post-processing, e.g.\ for comparison and overlap with hydrogenic radial wave functions, or for recalculating the energy on the expansion of the wave function on the first $K$ natural orbitals,
\[
  E(K) = \sum_{k=1}^K (2l_k+1) 2d_k^2 h_{kk} + \sum_{jk}^K d_j d_k (2l_j+1)(2l_k+1) v_{jjkk}
\]
where $h_{jk}$ are the matrix elements on the natural orbitals $\chi_k(r)$ of the zero-order non-interacting Hamiltonian of the helium atom, kinetic plus external potential due to the nuclei; whereas $v_{ijkl}$ are the Coulomb many-body interaction $v(r,r')$ matrix elements on natural orbitals.

\begin{table}[b]
\centering
\begin{tabular}{clcrr}
\toprule
n & NO & M & $\Delta n(M) $ & $\Delta E(M)$ \\
  &    &   &  & (mHa) \\
\midrule
1 & $1s$ & 1 & $1.6 \cdot 10^{-2}$ & 42.1\\
2 & $2s,2p$ & 3 & $8.2 \cdot 10^{-4}$ & 6.29\\
3 & $3s,3p,3d$ & 6 & $1.4 \cdot 10^{-4}$ & 2.02\\
4 & $4s,4p,4d,4f$ & 10 & $3.7 \cdot 10^{-5}$ & 0.89\\
5 & $5s,5f,5d,5g,5p$ & 15 & $1.3 \cdot 10^{-5}$ & 0.47\\
6 & $6g,6f,6h,6d,6s,6p$ & 21 & $5.7 \cdot 10^{-6}$ & 0.28\\
7 & $7h,7g,7i,7f,7d,7p,7s$ & 28 & $2.8 \cdot 10^{-6}$ & 0.18\\
8 & $8i,8h,8k,8g,8f,8d,8p,8s$ & 36 & $1.5 \cdot 10^{-6}$ & 0.12\\
\midrule
60 & 9s \ldots 60k & 480 & $6.2 \cdot 10^{-7}$ &  \\
\bottomrule
\end{tabular}
\caption{Helium atom natural orbital contribution to the total occupation and energy for the calculation at $n_r=60$, $l_\mathrm{max}=7$.
1st column: shell $n$; 2nd: implied $nl$ natural orbitals; 3rd: total number of $nl$ implied natural orbitals; 4th: missing occupation $\Delta n(M) = 2 - \sum_{nl}^M (2l+1) n_{nl}$ up to $M$ subshells $nl$;
5th: total energy error $\Delta E(M) = E(M) - E_\mathrm{exact}$ with respect to the wave function reference energy (coincident with the error wrt the exact total energy value for He).
After the $n=8$ shell the total number of $nl$ subshells is $M=36$ ($K=204$ orbitals counting also the $m=2l+1$ degeneracy).
}
\label{tab:he}
\end{table}

The quoted results are obtained for a Hylleraas wave function at $\omega=9$ of 125 terms providing a total energy of $E_0 = -2.903724344$~Ha exact up to $3.3  \cdot  10^{-8}$~Ha absolute error \cite{Schwartz06,NakashimaNakatsuji07} or $1.1  \cdot  10^{-8}$ relative error (for comparison the wave functions at $\omega=8$ and 10, with 95 and 161 terms respectively, have an accuracy of $7.2  \cdot  10^{-8}$ and $1.1  \cdot  10^{-8}$~Ha, respectively).
The overall accuracy on the occupations can be evaluated by the missing occupation
\[
  \Delta n = 2 - \sum_k n_k
  ,
\]
which however mostly depends on $l_\mathrm{max}$.
At $l_\mathrm{max} = 5$, we have checked that $\Delta n = 2 - \sum_k n_k = 2.4  \cdot  10^{-6}$ for all wave functions with 95, 125 and 161 terms.
On the other hand $l_\mathrm{max} = 7$ will provide $\Delta n = 2 - \sum_k n_k = 6.2 \cdot 10^{-7}$.
Anyway, at $l_\mathrm{max} = 5$ the digits we quote for the occupation numbers $n_k$ are all significative.
We have used a grid of $n_r \times n_u = 60 \times 48$ which introduces an error that can be first evaluated on the normalization of the wave function,
\[
  \Delta_\mathrm{grid} = 1 - \langle \Psi | \Psi \rangle_\mathrm{grid}
   = 9 \cdot 10^{-7}
   ,
\]
and we have also checked that a grid of $80 \times 64$ gives total energies equal within $10^{-6}$ Ha.
In any case we use the wave function normalization on the grid to renormalize the occupation numbers in order to compensate grid errors at numerator and denominator.

In Table~\ref{tab:he} we report the truncation errors with respect to the number of considered natural orbitals on the occupations $\Delta n(M) = 2 - \sum_{nl}^M (2l+1) n_{nl}$ and on the total energy $\Delta E(M) = E(M) - E_\mathrm{exact}$.
The occupations converge much more quickly than the total energy which converges as around $n^{-2.5}$--$n^{-3}$ with the shell number.
With only the first $\chi_{1s}(r)$ natural orbital, the total energy is $-2.8616540$ Ha, that is $26\,\mu$Ha above the Hartree--Fock limit of $-2.8616800$: natural orbitals are not Hartree-Fock orbitals.
Hartree-Fock optimizes the single $\phi_{1s}^\mathrm{HF}(r)$ orbital at the basis of the helium atom Slater determinant such as to reduce at minimum the energy.
This does not coincide with the definition of the first natural orbital.
Nevertheless, the series on NO orbitals has the most rapid convergence: at the $n=5$ shell, that is $M=15$ subshells ($K=55$ orbitals including the $2l+1$ degeneracy), the error is already at 0.47~mHa, lower than the 0.5~mHa error \cite{herpa} one can get by a full configuration interaction (FCI) using the \textit{d-aug}-cc-pV5Z Gaussian basis set for a total of 105 HF orbitals.

\subsubsection{Cylindrical symmetry (e.g.\ H$_2$ and HeH$^+$)}

The case of H$_2$ molecule and HeH$^+$ dimers is more complicated.
Here we will explain how to extend the procedure on the helium atom and spherical symmetry to cylindrical symmetry.
We rewrite the James-Coolidge wave function of the $X^1\Sigma^+_g$ ground state in terms of the compact coordinate $x = \{\xi, \eta\}$, and the azimuthal angle $\varphi$ for each electron, $\Psi(x_1,x_2,\varphi_1,\varphi_2)$.
For cylindrical symmetry, $\Psi$ depends on angles only from $\varphi_{12} = \varphi_1-\varphi_2$ (directly associated to the $\rho$ or $r_{12}$ coordinate), over which the function is even.
We can then expand it on a Fourier series (the choice of the constants and of labels will appear clear in the next)
\begin{eqnarray*}
  \Psi(x_1,x_2,\varphi_{12}) &=& \frac{1}{2\pi} K_0(x_1,x_2) +
  \\ && + \frac{1}{\pi} \sum_{\lambda \geq 1} K_\lambda(x_1,x_2) \cos(\lambda \varphi_{12})
  ,
\end{eqnarray*}
 with Fourier coefficients
\begin{equation}
  K_\lambda(x_1,x_2) = \int_0^{2\pi} \dd\varphi_{12} \,  \cos(\lambda \varphi_{12}) \Psi(x_1,x_2,\varphi_{12})
  .
  \label{eq:FourierCoeff}
\end{equation}
Introducing the Fourier orthonormal angular functions basis set $f_{c\lambda}(\varphi) = \cos(\lambda \varphi) / \sqrt{\pi}$, $f_{s\lambda}(\varphi)  = \sin(\lambda \varphi) / \sqrt{\pi}$ for $\lambda\geq 1$, and $f_{c0} = 1/\sqrt{2\pi}$, $f_{s0} = 0$, the wave function becomes
\[
  \Psi = \sum_{\lambda \geq 0} K_\lambda(x_1,x_2) \sum_{\nu=c,s}
    f_{\nu\lambda}(\varphi_1) f_{\nu\lambda}(\varphi_2)
    .
\]
We succeeded in splitting the wave function in at least the azimuthal $f_{\nu\lambda}(\varphi)$ parts of its natural orbitals, in contrast to the helium atom where we can split the full angular parts $Y_{lm}(\theta,\varphi)$.
As in He, the kernel is diagonal by blocks, here indexed by the $\lambda$ quantum number, associated to the absolute value $|m_l|$ of the angular momentum projection $l_z$ along the $z$ molecular nuclear axis.
Every 2D eigenfunction $g(x)$ of $K_\lambda$ with eigenvalue $d$,
\begin{equation}
  \int \dd x' \, K(x,x') g(x') = d g(x)
  ,
  \label{eq:eigenprobl}
\end{equation}
will provide a natural orbital $\chi(x,\varphi) = g(x)f(\varphi)$ with occupation $n = 2 d^2$.
The 6D problem is therefore reduced to a set $\lambda = 0, \ldots \lambda_\mathrm{max}$ of eigensystems, in this case in 2D, $x=\{\xi,\eta\}$.

To calculate the $K_\lambda(x_1,x_2)$, the integral Eq.~(\ref{eq:FourierCoeff}) on $\varphi_{12}$ is performed by a standard trapezoidal rule, exponentially convergent for periodic smooth functions.
Since $\Psi$ is even in $\varphi_{12}$, we sum over a grid of $n_\varphi$ points between $[0,\pi]$ and take the double.

For the grid in $x = \{\xi, \eta \}$, since the James-Coolidge wave function decays as $e^{-\alpha \xi}$ for both electrons (nuclear cusp), like for helium we use a Gauss-Laguerre quadrature grid of $n_\xi$ nodes $\xi_i$ rescaled by $2\alpha$, and weights $w^\xi_i$,
\[
  \xi_i = 1 + \frac{t_i}{2\alpha}
  , \qquad
  w^\xi_i = \frac{w_i^L e^{t_i}}{2\alpha}
  .
\]
For $\eta$ we use a standard Gauss-Legendre quadrature grid with $n_\eta$ nodes $\eta_i$ and weights $w^\eta_i$.
Since the volume element is $d\tau = (R/2)^3 (\xi^2 - \eta^2) d\xi d\eta d\varphi$, the full total weight of each node $i=\{i_\xi,i_\eta\}$ including the Jacobian is
\[
  W_i = w^\xi_{i_\xi} w^\eta_{i_\eta} (R/2)^3 (\xi^2_{i_\xi} - \eta^2_{i_\eta})
  .
\]

The eigensystem problem Eq.~(\ref{eq:eigenprobl}) on the discretized grid becomes also in this case $\sum_j K_\lambda(x_i,x_j) W_j g_j = d g_i$, and we again symmetrize the $KW$ matrix by a  change of variable $u_i = \sqrt{W_i} g_i$, to get the symmetric matrix,
\[
  \tilde{K}_{ij} = \sqrt{W_i} K_\lambda(x_i,x_j) \sqrt{W_j}
  ,
\]
so to solve the simpler symmetric eigenvalue problem $\tilde{K} u = d u$.
The natural orbitals on the nodes are $g_i = u_i/\sqrt{W_i}$ and the orthonormality of the eigenvectors $\sum_i u_i^2 = 1$ is equivalent to the normalization of the orbitals on the quadrature grid $\sum_i W_i g_i^2 = 1$.
The eigenvalues are directly the L\"owdin-Shull coefficients $d_k$.

\begin{table}[t]
\centering
\begin{tabular}{llrr}
\toprule
NO & $n_k$ & grid $|\Delta n|$ & wfn $|\Delta n|$\\
& & $n_x = 1200 \to 1728$ & $\omega=5\to6$ \\
\midrule
$1\sigma_g$ & 1.964\,439 & $8 \cdot 10^{-7}$ & $7 \cdot 10^{-7}$ \\
$1\sigma_u$ & $1.97758 \cdot 10^{-2}$ & $2 \cdot 10^{-7}$ & $7 \cdot 10^{-7}$ \\
$2\sigma_g$ & $5.9959 \cdot 10^{-3}$ & $7 \cdot 10^{-8}$ & $2 \cdot 10^{-7}$ \\
$1\pi_u$    & $4.2381 \cdot 10^{-3}$ & $1 \cdot 10^{-7}$ & $1 \cdot 10^{-7}$ \\
$3\sigma_g$ & $1.966 \cdot 10^{-4}$ & $2 \cdot 10^{-8}$ & $8 \cdot 10^{-7}$ \\
$2\sigma_u$ & $1.899 \cdot 10^{-4}$ & $1 \cdot 10^{-8}$ & $6 \cdot 10^{-7}$ \\
$1\pi_g$    & $1.428 \cdot 10^{-4}$ & $2 \cdot 10^{-8}$ & $1 \cdot 10^{-7}$ \\
$1\delta_g$ & $8.80 \cdot 10^{-5}$ & $1 \cdot 10^{-8}$ & $1 \cdot 10^{-7}$ \\
$2\pi_u$    & $8.58 \cdot 10^{-5}$ & $1 \cdot 10^{-8}$ & $3 \cdot 10^{-7}$ \\
$4\sigma_g$ & $8.56 \cdot 10^{-5}$ & $1 \cdot 10^{-8}$ & $5 \cdot 10^{-8}$ \\
\bottomrule
\end{tabular}
\caption{
H$_2$ spin summed natural occupations $n_k$ convergence.
The $n_k$ calculated with the James-Coolidge wavefunction at $\omega=6$ (138 terms),
$n_\xi \times n_\eta \times n_\varphi = 48\times36\times49$ grids, and $\lambda_\mathrm{max} = 5$,
are converged at least within $10^{-6}$.
The grid error is primarily evaluated by the wave function normalization
$1 - \langle\psi|\psi\rangle_\mathrm{grid} = 1 \cdot 10^{-6}$.
The 3rd column ``grid $|\Delta n|$'' reports the variation of $n_k$ upon increase of the grid
from $n_\xi \times n_\eta = 40\times30$ to $48\times36$; from $32\times24$ to $40\times30$ the
variation is about twice as large.
The last column ``wfn $|\Delta n|$'' reports the variation of $n_k$ under increase of the JC wave
function accuracy from $\omega=5$ to 6 (78 to 138 terms).
The convergence with respect to $\lambda_\mathrm{max}=5$ can be estimated from the missing
occupation $2-\sum_k n_k = 8 \cdot 10^{-7}$.
}
\label{tab:h2nconv}
\end{table}

After diagonalization, the natural orbitals are classified according to the following rules:
$\lambda = \sigma, \pi, \delta, \varphi, \gamma, \ldots$ is fixed by the block $\lambda=0, 1, 2, 3, 4$.
The $g/u$ parity is associated to the symmetry of the eigenvector for $\eta \to - \eta$ by a factor $(-1)^\lambda$.
In practice it is determined by the sign of $(-1)^\lambda \sum g(\xi,\eta) g(\xi,-\eta)$ summed on the grid.
Once determined the $(\lambda,g/u)$ character, the principal quantum number $n$ is determined by decreasing occupation.

\begin{table}[t]
\centering
\begin{tabular}{rlccc}
\toprule
$K$ & NO & $\Delta n(K)$ & $\Delta E_\mathrm{LS}(K)$ & $\Delta E_{\rm FCI}(K)$ (mHa)\\
\midrule
1   & $1\sigma_g$  & $3.6 \cdot 10^{-2}$ & 41.0  & 41.0\\
2   & $1\sigma_u$  & $1.6 \cdot 10^{-2}$ & 22.5  & 22.4\\
3   & $2\sigma_g$  & $9.8 \cdot 10^{-3}$ & 15.1  & 15.0\\
5   & $1\pi_u$     & $1.3 \cdot 10^{-3}$ & 4.56  & 4.46\\
7   & $2\sigma_u$  & $9.3 \cdot 10^{-4}$ & 3.50  & 3.45\\
11  & $1\delta_g$  & $4.7 \cdot 10^{-4}$ & 2.26  & 2.23\\
13  & $2\pi_u$     & $2.9 \cdot 10^{-4}$ & 1.70 & 1.68 \\
14  & $4\sigma_g$  & $2.1 \cdot 10^{-4}$ & 1.40  & 1.39\\
22  & $1\delta_u$  & $1.1 \cdot 10^{-4}$ & 0.922 & 0.913\\
30  & $6\sigma_g$  & $5.6 \cdot 10^{-5}$ & 0.610 & 0.605\\
43  & $2\delta_u$  & $3.2 \cdot 10^{-5}$ & 0.429 & 0.426\\
56  & $7\sigma_u$  & $1.9 \cdot 10^{-5}$ & 0.315 & 0.314\\
72  & $1\gamma_u$  & $1.3 \cdot 10^{-5}$ & 0.245 & 0.244\\
98  & $10\pi_u$    & $7.5 \cdot 10^{-6}$ & 0.182 & 0.181\\
122 & $15\sigma_g$ & $5.2 \cdot 10^{-6}$ & 0.147 & 0.147\\
150 & $13\pi_u$    & $3.7 \cdot 10^{-6}$ & 0.128 & 0.128\\
200 & $10\delta_u$ & $2.5 \cdot 10^{-6}$ & 0.111 & 0.110\\
256 & $16\pi_g$    & $1.8 \cdot 10^{-6}$ & 0.102 & 0.100\\
\midrule
19008 & rest & $8.0 \cdot 10^{-7}$ & & \\
\bottomrule
\end{tabular}
\caption{H$_2$ (at $R=1.4$ bohr) natural orbital contribution to the total occupation and energy
for the calculation with the James-Coolidge wave function at $\omega=6$ and 138 terms, grids of
$n_x = n_\xi \times n_\eta = 48 \times 36 = 1728$ (and $n_\varphi=49$) and $\lambda_\mathrm{max} = 5$.
1st column: total number $K$ of implied NO (including also degenerate partners);
2nd: last implied natural orbital (in order of decreasing occupation);
3rd: missing occupation $\Delta n(K)=2-\sum_k^K n_k$;
4th: error $\Delta E_\mathrm{LS}(K) = E_\mathrm{LS}(K) - E_\mathrm{exact}$ of the L\"owdin-Shull NO expansion truncated to $K$ orbitals, with respect to the
exact energy (mHa);
5th: energy error  $\Delta E_\mathrm{FCI}(K) = E_\mathrm{FCI}(K) - E_\mathrm{exact}$ (mHa)  of the full configuration interaction (FCI) reoptimization built on Slater
determinants of the same $K$ NO;
$E_\mathrm{exact}=-1.1744757142$~Ha \cite{Pachucki10}.
The numerical uncertainty of $E(K)$ is $\le 1\,\mu$Ha.
The last line is the overall total up to $K= 1728 \cdot (1+2\cdot5)=19008$ orbitals with their partners.
}
\label{tab:noenergy}
\end{table}

Our convergence parameters are $\lambda_\mathrm{max} = 5$, $n_\varphi = 49$, $n_\xi \times n_\eta = 48 \times 36 = 1728$ (for the symmetry $\Psi(r_1,r_2) = \Psi(r_2,r_1)$ it is sufficient to evaluate the upper triangle $1728\cdot 1729 / 2 = 1\,493\,856$ couples of nodes).
The grid error evaluated on the normalization of the wave function is $\Delta_\mathrm{grid} = 1 - \langle \Psi | \Psi \rangle_\mathrm{grid} = 1 \cdot 10^{-6}$, again used to renormalize the occupations for numerator/denominator compensation of grid errors.
We have also checked the convergence against grids at $n_\xi \times n_\eta \times n_\varphi = 32 \times 24 \times 33$ and $40 \times 30 \times 41$: the occupations change by at most $8\cdot10^{-7}$ ($1\sigma_g$) from the $40\times30$ to the $48\times36$ grid, about half the change from $32\times24$ to $40\times30$.
The truncation at $\lambda_\mathrm{max} = 5$ is evaluated by the missing occupation $2 - \sum_k n_k = 8.0 \cdot 10^{-7}$, which includes also the residual grid error.
In Table~\ref{tab:h2nconv} it is possible to appreciate the convergence error associated both to grid sizes and also to the James-Coolidge wave function accuracy.
In Table~\ref{tab:noenergy} we report the missing occupation with respect to the number $K$ of included natural orbitals which gives an evaluation of the truncation error.
In the same table we also report the missing total energy measured with respect to the exact energy (the $0.2\,\mu$Ha error of our 138 terms $\omega=6$ James-Coolidge wave function does not change the table values) as a function of the natural orbitals $K$ included in the expansion.
The energy of the truncated expansion requires the one- and two-electron integrals of the natural orbitals, which are known only on the nodes:
each NO is projected by least squares on an elliptic Slater basis $e^{-\alpha\xi}\xi^a\eta^b[(\xi^2-1)(1-\eta^2)]^{|\lambda|/2}f_{\nu\lambda}(\varphi)$ ($a,b\le9$, 1100 functions),
the projected orbitals are orthonormalized by Gram-Schmidt in order of decreasing occupation,
and the integrals are computed on a grid from the orbital values, with the Neumann expansion of $1/r_{12}$.
The numerical uncertainty of $E(K)$ is $\le 1\,\mu$Ha (checked against $a,b\le10$ and the coarser grids).

\begin{figure*}[t]
\centering
\includegraphics[width=\textwidth]{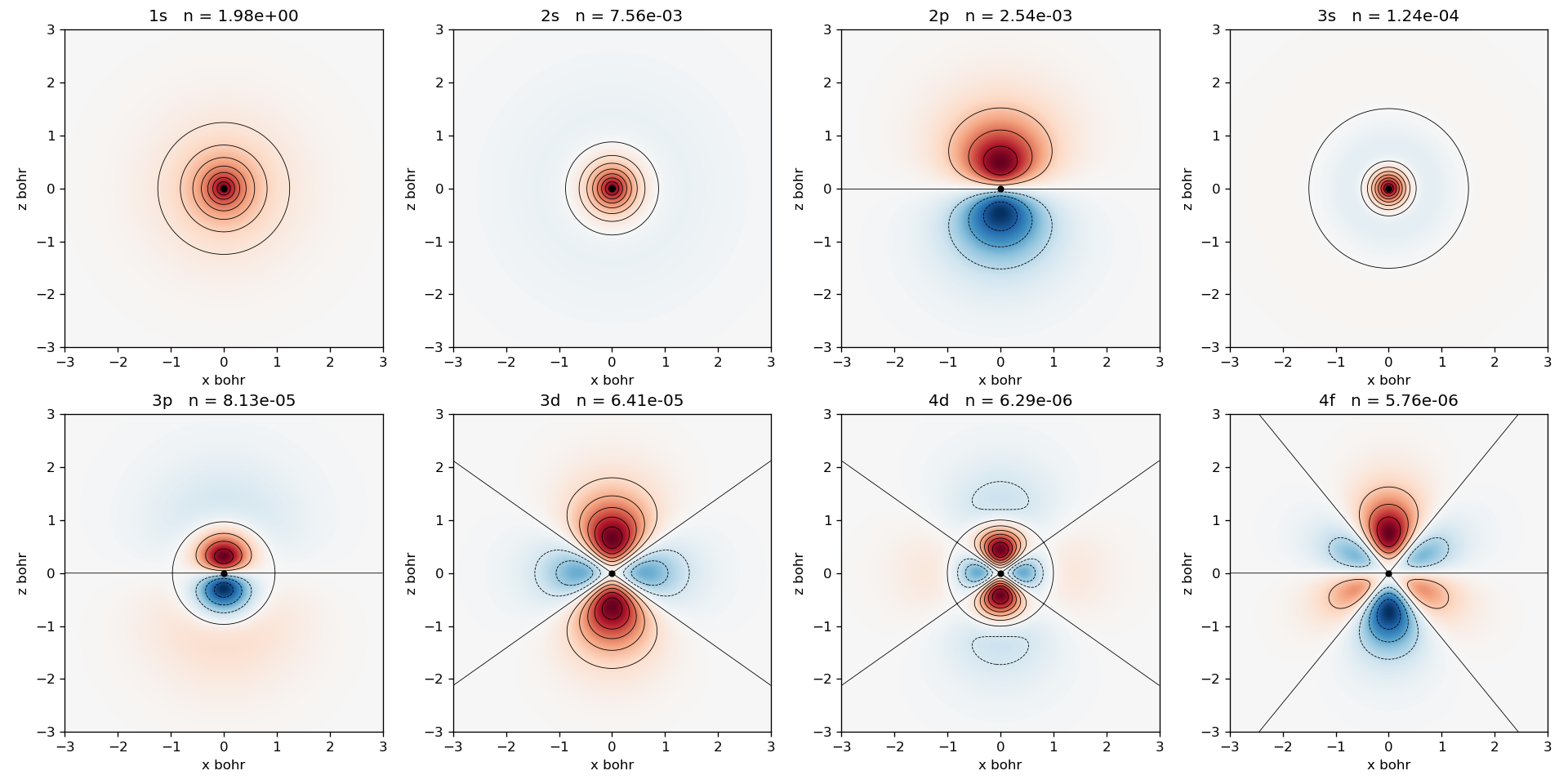}
\caption{Most relevant natural orbitals of He in the $x$--$z$ plane.
For $l>0$ the $m=0$ component is shown.
The color scale is normalized separately in each panel, and the sign is chosen so that $\tilde R>0$ near the nucleus.
}
\label{fig:heno}
\end{figure*}

In the same table we report also the missing energy for a full configuration interaction (FCI) calculation on top of Slater determinants built with the same natural orbitals.
The natural orbital expansion converges to the exact value of the energy (or in this case to the accurate value of the underlying James-Coolidge wave function): at $K=72$ it misses $0.245$ mHa, at $K=256$ $0.102$ mHa, decreasing roughly as $1/K$ up to $K\simeq150$ and then more slowly, the trace of the electron-electron cusp.
But at a finite number $K$ of natural orbitals, a FCI reoptimization should provide a better (lower) energy, closer to the exact result.
This is indeed the case.
But it can be clearly seen that, when built on NO instead of HF orbitals, a FCI has very limited possibility of improvement: at most $0.16$ mHa ($K=2$), and less than $1.2\,\mu$Ha from $K=72$ up to $K=256$.
The expansion on natural orbitals and occupations is already very close to the best optimization even at finite $K$.

\section{Helium atom natural orbitals}

In Fig.~\ref{fig:heno} we plot the first eight most interesting natural orbitals $\chi_k(\mathbf{r})$ on the $x$--$z$ plane.
We report also the corresponding occupation $n_k$.
They look similar to hydrogenic orbitals $\phi_{nlm}(\mathbf{r}) = R_{nl}(r) Y_{lm}(\theta,\phi)$ for their angular part, the spherical harmonics, are the same.
In reality this is not the case since their radial part are very different.

In the main part of this article we preferred to plot the comparison of the natural orbital $\tilde{R}_{nl}(r)$ and the Laguerre hydrogenic $R_{nl}(r)$ radial parts only.

In the present non-relativistic case, each $nl$ subshell is $(2l+1)$-fold degenerate: the occupation numbers $n_{nlm}$ and the absolute values of the wave function eigenvalues $|d_{nlm}|$ are independent of $m$.
As for their sign, only the first $d_{100}>0$ is positive, while all other $d_{nl0}<0$ are negative, as anticipated by L\"owdin and Shull \cite{LowdinShull56}.
However, for each subshell $nl$, half $l+1$ $m$ eigenvalues $d_{nlm}$ are negative and the remaining $l$ are positive.

\begin{figure*}[t]
\centering
\includegraphics[width=\textwidth]{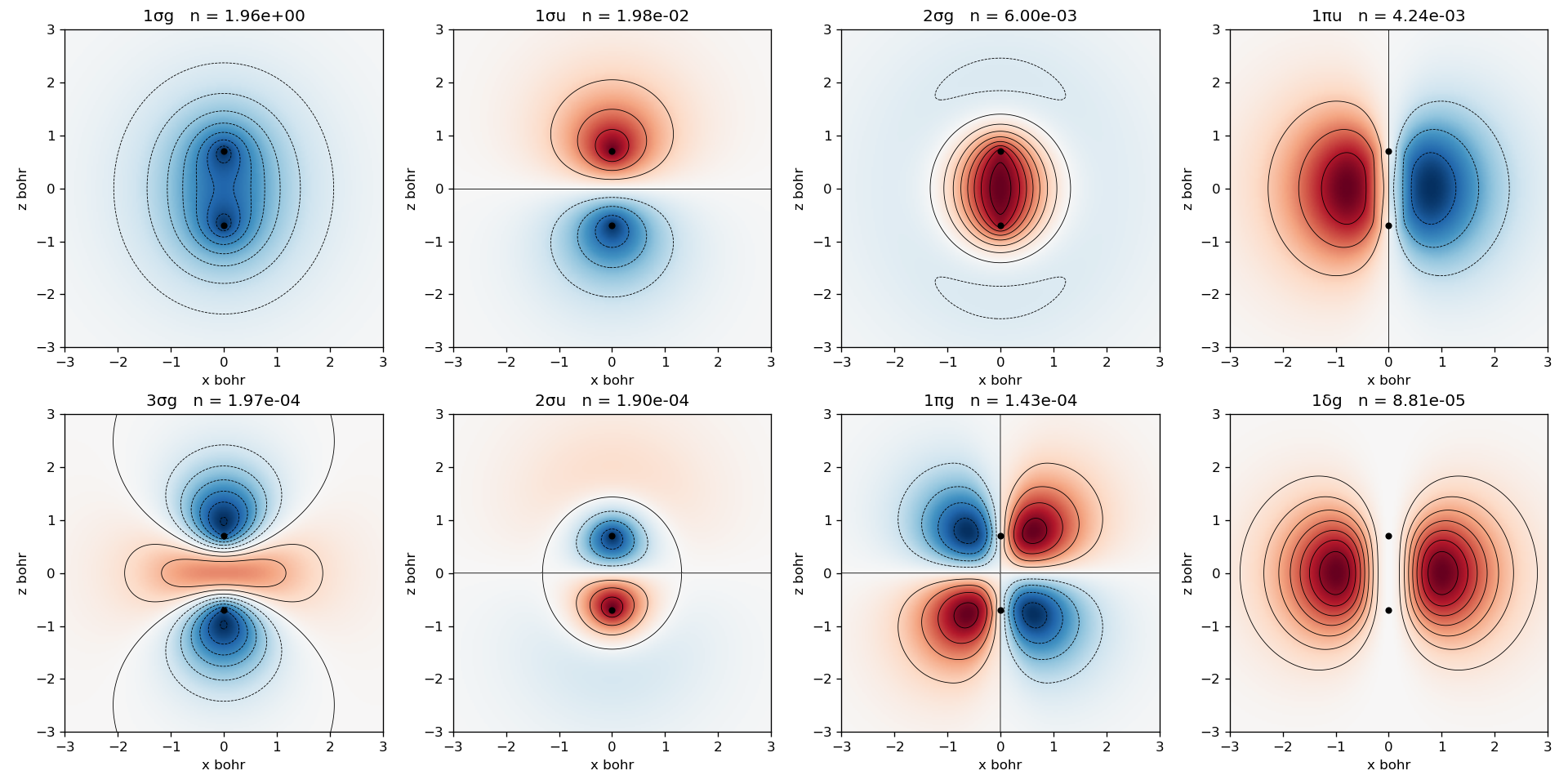}
\caption{First eight natural orbitals of H$_2$ at $R=1.4$ bohr in the $x$--$z$ plane. 
}
\label{fig:h2no}
\end{figure*}

\section{H$_2$ molecule natural orbitals}

In Fig.~\ref{fig:h2no}, we report the first eight natural orbitals of $H_2$ at $R=1.4$ bohr in the $x$--$z$ plane.
Each panel is labeled by its orbital symmetry and we also report the corresponding occupation numbers.
They look very much like independent-particle molecular orbitals, e.g.\ the single-particle orbitals of the H$_2^+$ ion which can be calculated exactly \cite{BransdenJoachain}.
In reality, like for the helium atom case, they are very different.

\begin{table}[b]
\centering
\begin{tabular}{lllllll}\toprule
 & & \multicolumn{2}{c}{$Z=1$} & \multicolumn{3}{c}{optimal $Z$}\\
NO & $n_k$ & AO & $S$ & AO & $Z$ & $S$\\\midrule
$1\sigma_g$ & 1.964 & $1s$ & 0.989 & $1s$ & 1.195 & 0.999\\
$1\sigma_u$ & $1.98 \cdot 10^{-2}$ & $1s$ & 0.981 & $1s$ & 1.242 & 0.998\\
$2\sigma_g$ & $6.00 \cdot 10^{-3}$ & $2s$ & 0.406 & $3s$ & 5.347 & 0.825\\
$1\pi_u$ & $4.24 \cdot 10^{-3}$ & $2p_x$ & 0.415 & $2p_x$ & 3.449 & 0.991\\
$3\sigma_g$ & $1.97 \cdot 10^{-4}$ & $2p_z$ & 0.301 & $2p_z$ & 4.661 & 0.718\\
$2\sigma_u$ & $1.90 \cdot 10^{-4}$ & $2p_z$ & 0.387 & $2s$ & 3.071 & 0.977\\
$1\pi_g$ & $1.43 \cdot 10^{-4}$ & $2p_x$ & 0.370 & $2p_x$ & 3.744 & 0.997\\
$1\delta_g$ & $8.80 \cdot 10^{-5}$ & $3d_{x^2-y^2}$ & 0.059 & $3d_{x^2-y^2}$ & 7.025 & 0.980\\
\bottomrule
\end{tabular}
\caption{Overlap $S$ between the natural orbitals of H$_2$ ($R=1.4$ bohr) and normalized combinations
of hydrogenic orbitals on the two protons, at $Z=1$ and at the charge that maximizes the overlap.}
\label{tab:h2hydopt}
\end{table}

On the other hand, some similarity can be found with the linear combination of atomic orbitals (LCAO) of the $Z=1$ hydrogen atom single-particle wave functions.
This results evident from the overlap $S$ (Table~\ref{tab:h2hydopt}) of the first two $1\sigma_g$ and $1\sigma_u$ NOs compared to the $\phi_{1s,g}^\mathrm{LCAO}$ and $\phi_{1s,u}^\mathrm{LCAO}$.
The reason of this exceptional large overlap will be explained in the next section where it will be evident also why for the other weak NOs, $Z=1$ hydrogen LCAO combinations have less resemblance.

Comparison of other weak NO with LCAO orbitals can be done relaxing the contraint on $Z$, that is letting again it free to adjust to an optimal $Z_\mathrm{opt}$ which maximizes the NO-LCAO overlap $|S(Z_\mathrm{opt}|$, both reported in Table~\ref{tab:h2hydopt}.
Notice that the choice of the AO to be paired with the NO is more ambiguous in this case.
Going through the NOs by decreasing occupation, each one is paired with the unused atomic orbital ($n\le3$) of its symmetry that has the largest overlap.
This pairing is a choice, and it can differ between the two values of $Z$: for instance $2\sigma_g$ goes from $2s$ to $3s$.
However, with respect to the case of the helium atom, here we have much more freedom to find an LCAO with very close resemblance to a given NO.
And this is indeed the case.
Letting $Z$ free, we can find LCAO orbitals which present large, even $S > 0.9$ overlaps with NOs, except the $n\sigma_g$ with $n>1$ cases where a single AO with a single $Z_\mathrm{opt}$ is unable to describe the NOs.
The corresponding effective charges $Z_\mathrm{opt}$ situate between 3 and 7, showing, like in He, that all the weak NOs are much more compact than LCAO orbitals and occupy the region of $1\sigma_g$.

\subsection{LCAO as natural orbitals of the Heitler-London wave function}

In this section, we will review LCAO and the Heitler-London (HL) approach, and show that the \textit{gerade}  and \textit{ungerade} LCAO orbitals out of the hydrogen atom $1s$ orbitals, are in fact the natural orbitals of the HL approximated wave function for the hydrogen molecule.
So that it is absolutely meaningful to compare the exact natural orbitals of H$_2$ with the HL natural orbitals.

The \textit{gerade} ($g$) and \textit{ungerade} ($u$) LCAO orbitals normalized to 1 are
\begin{eqnarray*}
  \phi^\mathrm{LCAO}_g(\mathbf{r}) &=& \frac{1}{\sqrt{2(1+I)}} [\phi_{1s}(\mathbf{r}-\mathbf{R}_A) + \phi_{1s}(\mathbf{r}-\mathbf{R}_B)]
  \\
  \phi^\mathrm{LCAO}_u(\mathbf{r}) &=& \frac{1}{\sqrt{2(1-I)}} [\phi_{1s}(\mathbf{r}-\mathbf{R}_A) - \phi_{1s}(\mathbf{r}-\mathbf{R}_B)]
\end{eqnarray*}
where here with $I$ we define the overlap between the two atomic orbitals on the A and B protons,
\[
  I(R) = \int \dd \mathbf{r} \, \phi_{1s}(\mathbf{r}-\mathbf{R}_A) \phi_{1s}(\mathbf{r}-\mathbf{R}_B)
  .
\]
Since they are identified by their $g/u$ parity, let's drop the LCAO label which is understood.
And since in this section we are just only considering the 1$s$ hydrogen atom orbitals, let's simplify the notation by dropping also the 1$s$ label $\phi(r) = \phi_{1s}(r)$.
The Heitler-London two-body symmetric wave function for the ground state singlet is
\begin{eqnarray*}
  && \Psi^\mathrm{HL}(\mathbf{r}_1,\mathbf{r}_2) = \frac{1}{\sqrt{2(1+I^2)}} \cdot
  \\ && \; \cdot
  [\phi(\mathbf{r}_1-\mathbf{R}_A) \phi(\mathbf{r}_2-\mathbf{R}_B) + \phi(\mathbf{r}_2-\mathbf{R}_A) \phi(\mathbf{r}_1-\mathbf{R}_B)]
  ,
\end{eqnarray*}
which is also normalized to 1.
Now the Heitler-London wave function can also be written in terms of the LCAO orbitals as
\begin{eqnarray}
  \Psi^\mathrm{HL}(r_1,r_2) &=&
  + \frac{1+I}{\sqrt{2(1+I^2)}} \phi_g(\mathbf{r}_1) \phi_g(\mathbf{r}_2)
  + \nonumber \\ &&
  - \frac{1-I}{\sqrt{2(1+I^2)}} \phi_u(\mathbf{r}_1) \phi_u(\mathbf{r}_2)
  ,
  \label{eq:HTNO}
\end{eqnarray}
which can be checked by replacing in $\phi_g(r)$ and $\phi_u(r)$ their LCAO definitions.
From the expression Eq.~(\ref{eq:HTNO}) we can see that the LCAO orbitals are the natural orbitals of the Heitler-London wave function.
The HL NO, that is, these LCAO orbitals are very close to the exact NO and their shape is almost correct: indeed the overlap with the exact NO is $S = 0.989$ and $0.981$ (see Table~\ref{tab:h2hydopt}).
The corresponding coefficients $d_k$ are
\begin{eqnarray}
  d_g &=& + \frac{1+I}{\sqrt{2(1+I^2)}}
  ,
  \\
  d_u &=& - \frac{1-I}{\sqrt{2(1+I^2)}}
  ,
\end{eqnarray}
which shows that also the Heitler-London wave function respects the L\"owdin-Shull sign rule.
The occupation numbers $n_k = 2d_k^2$ for the Heitler-London wave function are
\begin{eqnarray}
  n_g &=& \frac{(1+I)^2}{(1+I^2)}
  ,
  \\
  n_u &=& \frac{(1-I)^2}{(1+I^2)}
  .
\end{eqnarray}
The AB overlap integral can be evaluated to be (see Eq.~(9.52) and App.~9 of Ref.~\cite{BransdenJoachain})
\[
  I(R) \simeq e^{-R}(1 + R + R^2/3)
  ,
\]
which at $R=1.4$ a.u.\ is $I \simeq 0.753$ and therefore
\[
  n_u^\mathrm{HL} \simeq 0.039
  ,
\]
against the exact
\[
  n_{1\sigma_u} = 0.0198
  ,
\]
which shows that the Heitler-London wave function overestimates the left-right correlation by a factor 2.

The HL wave function has only these two natural orbitals $\phi^\mathrm{LCAO}_g$ and $\phi^\mathrm{LCAO}_u$, corresponding to the exact $1\sigma_g$ and $1\sigma_u$ NO.
All others, e.g.\ $2\sigma_g$, $1\pi_u$ represent the correlation beyond the first Slater determinant (called dynamical correlation in quantum chemistry) which the HL does not take into account.
For this reason the LCAO with $Z=1$ fails for them.

\bibliography{natorb}

\begin{thebibliography}{43}%
\makeatletter
\providecommand \@ifxundefined [1]{%
 \@ifx{#1\undefined}
}%
\providecommand \@ifnum [1]{%
 \ifnum #1\expandafter \@firstoftwo
 \else \expandafter \@secondoftwo
 \fi
}%
\providecommand \@ifx [1]{%
 \ifx #1\expandafter \@firstoftwo
 \else \expandafter \@secondoftwo
 \fi
}%
\providecommand \natexlab [1]{#1}%
\providecommand \enquote  [1]{``#1''}%
\providecommand \bibnamefont  [1]{#1}%
\providecommand \bibfnamefont [1]{#1}%
\providecommand \citenamefont [1]{#1}%
\providecommand \href@noop [0]{\@secondoftwo}%
\providecommand \href [0]{\begingroup \@sanitize@url \@href}%
\providecommand \@href[1]{\@@startlink{#1}\@@href}%
\providecommand \@@href[1]{\endgroup#1\@@endlink}%
\providecommand \@sanitize@url [0]{\catcode `\\12\catcode `\$12\catcode
  `\&12\catcode `\#12\catcode `\^12\catcode `\_12\catcode `\%12\relax}%
\providecommand \@@startlink[1]{}%
\providecommand \@@endlink[0]{}%
\providecommand \url  [0]{\begingroup\@sanitize@url \@url }%
\providecommand \@url [1]{\endgroup\@href {#1}{\urlprefix }}%
\providecommand \urlprefix  [0]{URL }%
\providecommand \Eprint [0]{\href }%
\providecommand \doibase [0]{https://doi.org/}%
\providecommand \selectlanguage [0]{\@gobble}%
\providecommand \bibinfo  [0]{\@secondoftwo}%
\providecommand \bibfield  [0]{\@secondoftwo}%
\providecommand \translation [1]{[#1]}%
\providecommand \BibitemOpen [0]{}%
\providecommand \bibitemStop [0]{}%
\providecommand \bibitemNoStop [0]{.\EOS\space}%
\providecommand \EOS [0]{\spacefactor3000\relax}%
\providecommand \BibitemShut  [1]{\csname bibitem#1\endcsname}%
\let\auto@bib@innerbib\@empty
\bibitem [{\citenamefont {Ring}\ and\ \citenamefont
  {Schuck}(1980)}]{RingSchuck}%
  \BibitemOpen
  \bibfield  {author} {\bibinfo {author} {\bibfnamefont {P.}~\bibnamefont
  {Ring}}\ and\ \bibinfo {author} {\bibfnamefont {P.}~\bibnamefont {Schuck}},\
  }\href@noop {} {\emph {\bibinfo {title} {The Nuclear Many-Body Problem}}}\
  (\bibinfo  {publisher} {Springer},\ \bibinfo {address} {New York},\ \bibinfo
  {year} {1980})\BibitemShut {NoStop}%
\bibitem [{\citenamefont {Martin}\ \emph {et~al.}(2016)\citenamefont {Martin},
  \citenamefont {Reining},\ and\ \citenamefont
  {Ceperley}}]{MartinReiningCeperley}%
  \BibitemOpen
  \bibfield  {author} {\bibinfo {author} {\bibfnamefont {R.}~\bibnamefont
  {Martin}}, \bibinfo {author} {\bibfnamefont {L.}~\bibnamefont {Reining}},\
  and\ \bibinfo {author} {\bibfnamefont {D.~M.}\ \bibnamefont {Ceperley}},\
  }\href@noop {} {\emph {\bibinfo {title} {Interacting Electrons}}}\ (\bibinfo
  {publisher} {University Press},\ \bibinfo {address} {Cambridge, England},\
  \bibinfo {year} {2016})\BibitemShut {NoStop}%
\bibitem [{\citenamefont {Helgaker}\ \emph {et~al.}(2008)\citenamefont
  {Helgaker}, \citenamefont {Jorgensen},\ and\ \citenamefont
  {Olsen}}]{HelgakerJorgensenOlsen}%
  \BibitemOpen
  \bibfield  {author} {\bibinfo {author} {\bibfnamefont {T.}~\bibnamefont
  {Helgaker}}, \bibinfo {author} {\bibfnamefont {P.}~\bibnamefont
  {Jorgensen}},\ and\ \bibinfo {author} {\bibfnamefont {J.}~\bibnamefont
  {Olsen}},\ }\href@noop {} {\emph {\bibinfo {title} {Molecular
  Electronic-structure Theory}}}\ (\bibinfo  {publisher} {Wiley},\ \bibinfo
  {year} {2008})\BibitemShut {NoStop}%
\bibitem [{\citenamefont {Needs}\ \emph {et~al.}(2010)\citenamefont {Needs},
  \citenamefont {Towler}, \citenamefont {Drummond},\ and\ \citenamefont
  {L{\'o}pez~R{\'i}os}}]{Needs10}%
  \BibitemOpen
  \bibfield  {author} {\bibinfo {author} {\bibfnamefont {R.~J.}\ \bibnamefont
  {Needs}}, \bibinfo {author} {\bibfnamefont {M.~D.}\ \bibnamefont {Towler}},
  \bibinfo {author} {\bibfnamefont {N.~D.}\ \bibnamefont {Drummond}},\ and\
  \bibinfo {author} {\bibfnamefont {P.}~\bibnamefont {L{\'o}pez~R{\'i}os}},\
  }\href {https://doi.org/10.1088/0953-8984/22/2/023201} {\bibfield  {journal}
  {\bibinfo  {journal} {J. of Phys.: Cond. Matter}\ }\textbf {\bibinfo {volume}
  {22}},\ \bibinfo {pages} {023201} (\bibinfo {year} {2010})}\BibitemShut
  {NoStop}%
\bibitem [{\citenamefont {Georges}\ \emph {et~al.}(1996)\citenamefont
  {Georges}, \citenamefont {Kotliar}, \citenamefont {Krauth},\ and\
  \citenamefont {Rozenberg}}]{GeorgesRozemberg96}%
  \BibitemOpen
  \bibfield  {author} {\bibinfo {author} {\bibfnamefont {A.}~\bibnamefont
  {Georges}}, \bibinfo {author} {\bibfnamefont {G.}~\bibnamefont {Kotliar}},
  \bibinfo {author} {\bibfnamefont {W.}~\bibnamefont {Krauth}},\ and\ \bibinfo
  {author} {\bibfnamefont {M.~J.}\ \bibnamefont {Rozenberg}},\ }\href
  {https://doi.org/10.1103/RevModPhys.68.13} {\bibfield  {journal} {\bibinfo
  {journal} {Rev. Mod. Phys.}\ }\textbf {\bibinfo {volume} {68}},\ \bibinfo
  {pages} {13} (\bibinfo {year} {1996})}\BibitemShut {NoStop}%
\bibitem [{\citenamefont {Hedin}(1965)}]{Hedin65}%
  \BibitemOpen
  \bibfield  {author} {\bibinfo {author} {\bibfnamefont {L.}~\bibnamefont
  {Hedin}},\ }\href {https://doi.org/10.1103/PhysRev.139.A796} {\bibfield
  {journal} {\bibinfo  {journal} {Phys. Rev.}\ }\textbf {\bibinfo {volume}
  {139}},\ \bibinfo {pages} {A796} (\bibinfo {year} {1965})}\BibitemShut
  {NoStop}%
\bibitem [{\citenamefont {Hohenberg}\ and\ \citenamefont
  {Kohn}(1964)}]{HohenbergKohn64}%
  \BibitemOpen
  \bibfield  {author} {\bibinfo {author} {\bibfnamefont {P.}~\bibnamefont
  {Hohenberg}}\ and\ \bibinfo {author} {\bibfnamefont {W.}~\bibnamefont
  {Kohn}},\ }\href {https://doi.org/10.1103/PhysRev.136.8864} {\bibfield
  {journal} {\bibinfo  {journal} {Phys. Rev.}\ }\textbf {\bibinfo {volume}
  {136}},\ \bibinfo {pages} {B864} (\bibinfo {year} {1964})}\BibitemShut
  {NoStop}%
\bibitem [{\citenamefont {Kohn}\ and\ \citenamefont {Sham}(1965)}]{KohnSham65}%
  \BibitemOpen
  \bibfield  {author} {\bibinfo {author} {\bibfnamefont {W.}~\bibnamefont
  {Kohn}}\ and\ \bibinfo {author} {\bibfnamefont {L.~J.}\ \bibnamefont
  {Sham}},\ }\href {https://doi.org/10.1103/PhysRev.140.A1133} {\bibfield
  {journal} {\bibinfo  {journal} {Phys. Rev.}\ }\textbf {\bibinfo {volume}
  {140}},\ \bibinfo {pages} {A1133} (\bibinfo {year} {1965})}\BibitemShut
  {NoStop}%
\bibitem [{\citenamefont {Gilbert}(1975)}]{Gilbert75}%
  \BibitemOpen
  \bibfield  {author} {\bibinfo {author} {\bibfnamefont {T.~L.}\ \bibnamefont
  {Gilbert}},\ }\href {https://doi.org/10.1103/PhysRevB.12.2111} {\bibfield
  {journal} {\bibinfo  {journal} {Phys. Rev. B}\ }\textbf {\bibinfo {volume}
  {12}},\ \bibinfo {pages} {2111} (\bibinfo {year} {1975})}\BibitemShut
  {NoStop}%
\bibitem [{\citenamefont {M{\"u}ller}(1984)}]{Muller84}%
  \BibitemOpen
  \bibfield  {author} {\bibinfo {author} {\bibfnamefont {A.~M.~K.}\
  \bibnamefont {M{\"u}ller}},\ }\href
  {https://doi.org/10.1016/0375-9601(84)91034-X} {\bibfield  {journal}
  {\bibinfo  {journal} {Phys. Lett. A}\ }\textbf {\bibinfo {volume} {105}},\
  \bibinfo {pages} {446} (\bibinfo {year} {1984})}\BibitemShut {NoStop}%
\bibitem [{\citenamefont {Pernal}\ and\ \citenamefont
  {Giesbertz}(2016)}]{PernalGiesbertz16}%
  \BibitemOpen
  \bibfield  {author} {\bibinfo {author} {\bibfnamefont {K.}~\bibnamefont
  {Pernal}}\ and\ \bibinfo {author} {\bibfnamefont {K.~J.~H.}\ \bibnamefont
  {Giesbertz}},\ }in\ \href {https://doi.org/10.1007/128_2015_624} {\emph
  {\bibinfo {booktitle} {Many-Electron Approaches in Physics, Chemistry and
  Mathematics}}},\ \bibinfo {series} {Topics in Current Chemistry}, Vol.\
  \bibinfo {volume} {368}\ (\bibinfo  {publisher} {Springer},\ \bibinfo {year}
  {2016})\ p.\ \bibinfo {pages} {125}\BibitemShut {NoStop}%
\bibitem [{\citenamefont {L{\"o}wdin}(1955)}]{Lowdin55}%
  \BibitemOpen
  \bibfield  {author} {\bibinfo {author} {\bibfnamefont {P.-O.}\ \bibnamefont
  {L{\"o}wdin}},\ }\href {https://doi.org/10.1103/PhysRev.97.1474} {\bibfield
  {journal} {\bibinfo  {journal} {Phys. Rev.}\ }\textbf {\bibinfo {volume}
  {97}},\ \bibinfo {pages} {1474} (\bibinfo {year} {1955})}\BibitemShut
  {NoStop}%
\bibitem [{\citenamefont {Huotari}\ \emph {et~al.}(2010)\citenamefont
  {Huotari}, \citenamefont {Soininen}, \citenamefont {Pylkkanen}, \citenamefont
  {Hamalainen}, \citenamefont {Issolah}, \citenamefont {Titov}, \citenamefont
  {McMinis}, \citenamefont {Kim}, \citenamefont {Esler}, \citenamefont
  {Ceperley}, \citenamefont {Holzmann},\ and\ \citenamefont
  {Olevano}}]{HuotariOlevano10}%
  \BibitemOpen
  \bibfield  {author} {\bibinfo {author} {\bibfnamefont {S.}~\bibnamefont
  {Huotari}}, \bibinfo {author} {\bibfnamefont {J.~A.}\ \bibnamefont
  {Soininen}}, \bibinfo {author} {\bibfnamefont {T.}~\bibnamefont {Pylkkanen}},
  \bibinfo {author} {\bibfnamefont {K.}~\bibnamefont {Hamalainen}}, \bibinfo
  {author} {\bibfnamefont {A.}~\bibnamefont {Issolah}}, \bibinfo {author}
  {\bibfnamefont {A.}~\bibnamefont {Titov}}, \bibinfo {author} {\bibfnamefont
  {J.}~\bibnamefont {McMinis}}, \bibinfo {author} {\bibfnamefont
  {J.}~\bibnamefont {Kim}}, \bibinfo {author} {\bibfnamefont {K.}~\bibnamefont
  {Esler}}, \bibinfo {author} {\bibfnamefont {D.~M.}\ \bibnamefont {Ceperley}},
  \bibinfo {author} {\bibfnamefont {M.}~\bibnamefont {Holzmann}},\ and\
  \bibinfo {author} {\bibfnamefont {V.}~\bibnamefont {Olevano}},\ }\href
  {https://doi.org/10.1103/PhysRevLett.105.086403} {\bibfield  {journal}
  {\bibinfo  {journal} {Phys. Rev. Lett.}\ }\textbf {\bibinfo {volume} {105}},\
  \bibinfo {pages} {086403} (\bibinfo {year} {2010})}\BibitemShut {NoStop}%
\bibitem [{\citenamefont {Coleman}(1963)}]{Coleman63}%
  \BibitemOpen
  \bibfield  {author} {\bibinfo {author} {\bibfnamefont {A.~J.}\ \bibnamefont
  {Coleman}},\ }\href {https://doi.org/10.1103/RevModPhys.35.668} {\bibfield
  {journal} {\bibinfo  {journal} {Rev. Mod. Phys.}\ }\textbf {\bibinfo {volume}
  {35}},\ \bibinfo {pages} {668} (\bibinfo {year} {1963})}\BibitemShut
  {NoStop}%
\bibitem [{\citenamefont {L{\"o}wdin}\ and\ \citenamefont
  {Shull}(1956)}]{LowdinShull56}%
  \BibitemOpen
  \bibfield  {author} {\bibinfo {author} {\bibfnamefont {P.-O.}\ \bibnamefont
  {L{\"o}wdin}}\ and\ \bibinfo {author} {\bibfnamefont {H.}~\bibnamefont
  {Shull}},\ }\href {https://doi.org/10.1103/PhysRev.101.1730} {\bibfield
  {journal} {\bibinfo  {journal} {Phys. Rev.}\ }\textbf {\bibinfo {volume}
  {101}},\ \bibinfo {pages} {1730} (\bibinfo {year} {1956})}\BibitemShut
  {NoStop}%
\bibitem [{\citenamefont {Hylleraas}(1929)}]{Hylleraas29}%
  \BibitemOpen
  \bibfield  {author} {\bibinfo {author} {\bibfnamefont {E.~A.}\ \bibnamefont
  {Hylleraas}},\ }\href {https://doi.org/10.1007/BF01375457} {\bibfield
  {journal} {\bibinfo  {journal} {Z. Phys.}\ }\textbf {\bibinfo {volume}
  {54}},\ \bibinfo {pages} {347} (\bibinfo {year} {1929})}\BibitemShut
  {NoStop}%
\bibitem [{\citenamefont {Nakashima}\ and\ \citenamefont
  {Nakatsuji}(2007)}]{NakashimaNakatsuji07}%
  \BibitemOpen
  \bibfield  {author} {\bibinfo {author} {\bibfnamefont {H.}~\bibnamefont
  {Nakashima}}\ and\ \bibinfo {author} {\bibfnamefont {H.}~\bibnamefont
  {Nakatsuji}},\ }\href {https://doi.org/10.1063/1.2801981} {\bibfield
  {journal} {\bibinfo  {journal} {J. Chem. Phys.}\ }\textbf {\bibinfo {volume}
  {127}},\ \bibinfo {pages} {224104} (\bibinfo {year} {2007})}\BibitemShut
  {NoStop}%
\bibitem [{\citenamefont {Schwartz}(2006{\natexlab{a}})}]{Schwartz06}%
  \BibitemOpen
  \bibfield  {author} {\bibinfo {author} {\bibfnamefont {C.}~\bibnamefont
  {Schwartz}},\ }\href {https://doi.org/10.1142/S0218301306004648} {\bibfield
  {journal} {\bibinfo  {journal} {Int. J. Mod. Phys. E}\ }\textbf {\bibinfo
  {volume} {15}},\ \bibinfo {pages} {877} (\bibinfo {year}
  {2006}{\natexlab{a}})}\BibitemShut {NoStop}%
\bibitem [{\citenamefont {Schwartz}(2006{\natexlab{b}})}]{Schwartz06b}%
  \BibitemOpen
  \bibfield  {author} {\bibinfo {author} {\bibfnamefont {C.}~\bibnamefont
  {Schwartz}},\ }\href {https://doi.org/10.48550/arXiv.math-ph/0605018}
  {\bibfield  {journal} {\bibinfo  {journal} {arXiv:math-ph/0605018}\ }
  (\bibinfo {year} {2006}{\natexlab{b}})}\BibitemShut {NoStop}%
\bibitem [{\citenamefont {James}\ and\ \citenamefont
  {Coolidge}(1933)}]{JamesCoolidge33}%
  \BibitemOpen
  \bibfield  {author} {\bibinfo {author} {\bibfnamefont {H.~M.}\ \bibnamefont
  {James}}\ and\ \bibinfo {author} {\bibfnamefont {A.~S.}\ \bibnamefont
  {Coolidge}},\ }\href {https://doi.org/10.1063/1.1749252} {\bibfield
  {journal} {\bibinfo  {journal} {J. Chem. Phys.}\ }\textbf {\bibinfo {volume}
  {1}},\ \bibinfo {pages} {825} (\bibinfo {year} {1933})}\BibitemShut {NoStop}%
\bibitem [{\citenamefont {Pachucki}(2010)}]{Pachucki10}%
  \BibitemOpen
  \bibfield  {author} {\bibinfo {author} {\bibfnamefont {K.}~\bibnamefont
  {Pachucki}},\ }\href {https://doi.org/10.1103/PhysRevA.82.032509} {\bibfield
  {journal} {\bibinfo  {journal} {Phys. Rev. A}\ }\textbf {\bibinfo {volume}
  {82}},\ \bibinfo {pages} {032509} (\bibinfo {year} {2010})}\BibitemShut
  {NoStop}%
\bibitem [{\citenamefont {Li}\ \emph {et~al.}(2017{\natexlab{a}})\citenamefont
  {Li}, \citenamefont {Holzmann}, \citenamefont {Duchemin}, \citenamefont
  {Blase},\ and\ \citenamefont {Olevano}}]{hebse}%
  \BibitemOpen
  \bibfield  {author} {\bibinfo {author} {\bibfnamefont {J.}~\bibnamefont
  {Li}}, \bibinfo {author} {\bibfnamefont {M.}~\bibnamefont {Holzmann}},
  \bibinfo {author} {\bibfnamefont {I.}~\bibnamefont {Duchemin}}, \bibinfo
  {author} {\bibfnamefont {X.}~\bibnamefont {Blase}},\ and\ \bibinfo {author}
  {\bibfnamefont {V.}~\bibnamefont {Olevano}},\ }\href
  {https://doi.org/10.1103/PhysRevLett.118.163001} {\bibfield  {journal}
  {\bibinfo  {journal} {Phys. Rev. Lett.}\ }\textbf {\bibinfo {volume} {118}},\
  \bibinfo {pages} {163001} (\bibinfo {year} {2017}{\natexlab{a}})}\BibitemShut
  {NoStop}%
\bibitem [{\citenamefont {Li}\ \emph {et~al.}(2019)\citenamefont {Li},
  \citenamefont {Drummond}, \citenamefont {Schuck},\ and\ \citenamefont
  {Olevano}}]{herpa}%
  \BibitemOpen
  \bibfield  {author} {\bibinfo {author} {\bibfnamefont {J.}~\bibnamefont
  {Li}}, \bibinfo {author} {\bibfnamefont {N.~D.}\ \bibnamefont {Drummond}},
  \bibinfo {author} {\bibfnamefont {P.}~\bibnamefont {Schuck}},\ and\ \bibinfo
  {author} {\bibfnamefont {V.}~\bibnamefont {Olevano}},\ }\href
  {https://doi.org/10.21468/SciPostPhys.6.4.040} {\bibfield  {journal}
  {\bibinfo  {journal} {SciPost Phys.}\ }\textbf {\bibinfo {volume} {6}},\
  \bibinfo {pages} {040} (\bibinfo {year} {2019})}\BibitemShut {NoStop}%
\bibitem [{\citenamefont {Li}\ \emph {et~al.}(2017{\natexlab{b}})\citenamefont
  {Li}, \citenamefont {Holzmann}, \citenamefont {Duchemin}, \citenamefont
  {Blase},\ and\ \citenamefont {Olevano}}]{LiOlevano17}%
  \BibitemOpen
  \bibfield  {author} {\bibinfo {author} {\bibfnamefont {J.}~\bibnamefont
  {Li}}, \bibinfo {author} {\bibfnamefont {M.}~\bibnamefont {Holzmann}},
  \bibinfo {author} {\bibfnamefont {I.}~\bibnamefont {Duchemin}}, \bibinfo
  {author} {\bibfnamefont {X.}~\bibnamefont {Blase}},\ and\ \bibinfo {author}
  {\bibfnamefont {V.}~\bibnamefont {Olevano}},\ }\href
  {https://doi.org/10.1103/PhysRevLett.118.163001} {\bibfield  {journal}
  {\bibinfo  {journal} {Phys. Rev. Lett.}\ }\textbf {\bibinfo {volume} {118}},\
  \bibinfo {pages} {163001} (\bibinfo {year} {2017}{\natexlab{b}})}\BibitemShut
  {NoStop}%
\bibitem [{\citenamefont {Pachucki}(2012)}]{Pachucki12}%
  \BibitemOpen
  \bibfield  {author} {\bibinfo {author} {\bibfnamefont {K.}~\bibnamefont
  {Pachucki}},\ }\href {https://doi.org/10.1103/PhysRevA.85.042511} {\bibfield
  {journal} {\bibinfo  {journal} {Phys. Rev. A}\ }\textbf {\bibinfo {volume}
  {85}},\ \bibinfo {pages} {042511} (\bibinfo {year} {2012})}\BibitemShut
  {NoStop}%
\bibitem [{\citenamefont {Shull}\ and\ \citenamefont
  {L{\"o}wdin}(1955)}]{ShullLowdin55}%
  \BibitemOpen
  \bibfield  {author} {\bibinfo {author} {\bibfnamefont {H.}~\bibnamefont
  {Shull}}\ and\ \bibinfo {author} {\bibfnamefont {P.-O.}\ \bibnamefont
  {L{\"o}wdin}},\ }\href {https://doi.org/10.1063/1.1742296} {\bibfield
  {journal} {\bibinfo  {journal} {J. Chem. Phys.}\ }\textbf {\bibinfo {volume}
  {23}},\ \bibinfo {pages} {1362} (\bibinfo {year} {1955})}\BibitemShut
  {NoStop}%
\bibitem [{\citenamefont {Hutchinson}\ \emph {et~al.}(2013)\citenamefont
  {Hutchinson}, \citenamefont {Baker},\ and\ \citenamefont
  {Marsiglio}}]{HutchinsonMarsiglio13}%
  \BibitemOpen
  \bibfield  {author} {\bibinfo {author} {\bibfnamefont {J.}~\bibnamefont
  {Hutchinson}}, \bibinfo {author} {\bibfnamefont {M.}~\bibnamefont {Baker}},\
  and\ \bibinfo {author} {\bibfnamefont {F.}~\bibnamefont {Marsiglio}},\ }\href
  {https://doi.org/10.1088/0143-0807/34/1/111} {\bibfield  {journal} {\bibinfo
  {journal} {Eur. J. Phys.}\ }\textbf {\bibinfo {volume} {34}},\ \bibinfo
  {pages} {111} (\bibinfo {year} {2013})}\BibitemShut {NoStop}%
\bibitem [{\citenamefont {Nystr{\"o}m}(1930)}]{Nystrom1930}%
  \BibitemOpen
  \bibfield  {author} {\bibinfo {author} {\bibfnamefont {E.~J.}\ \bibnamefont
  {Nystr{\"o}m}},\ }\href@noop {} {\bibfield  {journal} {\bibinfo  {journal}
  {Acta Math.}\ }\textbf {\bibinfo {volume} {54}},\ \bibinfo {pages} {185}
  (\bibinfo {year} {1930})}\BibitemShut {NoStop}%
\bibitem [{\citenamefont {Atkinson}(1997)}]{Atkinson_1997}%
  \BibitemOpen
  \bibfield  {author} {\bibinfo {author} {\bibfnamefont {K.~E.}\ \bibnamefont
  {Atkinson}},\ }\href@noop {} {\emph {\bibinfo {title} {The Numerical Solution
  of Integral Equations of the Second Kind}}},\ Cambridge Monographs on Applied
  and Computational Mathematics\ (\bibinfo  {publisher} {Cambridge University
  Press},\ \bibinfo {year} {1997})\BibitemShut {NoStop}%
\bibitem [{\citenamefont {Bransden}\ and\ \citenamefont
  {Joachain}(1983)}]{BransdenJoachain}%
  \BibitemOpen
  \bibfield  {author} {\bibinfo {author} {\bibfnamefont {B.~H.}\ \bibnamefont
  {Bransden}}\ and\ \bibinfo {author} {\bibfnamefont {C.~J.}\ \bibnamefont
  {Joachain}},\ }\href@noop {} {\emph {\bibinfo {title} {Physics of atoms and
  molecules}}}\ (\bibinfo  {publisher} {Longman},\ \bibinfo {address}
  {London},\ \bibinfo {year} {1983})\ \bibinfo {note} {pages
  399-405}\BibitemShut {NoStop}%
\bibitem [{\citenamefont {Laaksonen}\ \emph {et~al.}(1983)\citenamefont
  {Laaksonen}, \citenamefont {Pyykkö},\ and\ \citenamefont
  {Sundholm}}]{LaaksonenSundholm83}%
  \BibitemOpen
  \bibfield  {author} {\bibinfo {author} {\bibfnamefont {L.}~\bibnamefont
  {Laaksonen}}, \bibinfo {author} {\bibfnamefont {P.}~\bibnamefont {Pyykkö}},\
  and\ \bibinfo {author} {\bibfnamefont {D.}~\bibnamefont {Sundholm}},\
  }\href@noop {} {\bibfield  {journal} {\bibinfo  {journal} {Int. J. of Quantum
  Chem.}\ }\textbf {\bibinfo {volume} {23}},\ \bibinfo {pages} {319} (\bibinfo
  {year} {1983})}\BibitemShut {NoStop}%
\bibitem [{\citenamefont {Perez}\ \emph {et~al.}(2026)\citenamefont {Perez},
  \citenamefont {Olevano}, \citenamefont {Sottile},\ and\ \citenamefont
  {Gorelov}}]{PerezGorelov26}%
  \BibitemOpen
  \bibfield  {author} {\bibinfo {author} {\bibfnamefont {C.~R.}\ \bibnamefont
  {Perez}}, \bibinfo {author} {\bibfnamefont {V.}~\bibnamefont {Olevano}},
  \bibinfo {author} {\bibfnamefont {F.}~\bibnamefont {Sottile}},\ and\ \bibinfo
  {author} {\bibfnamefont {V.}~\bibnamefont {Gorelov}},\ }\href
  {https://doi.org/10.48550/arXiv.2607.22273} {\bibfield  {journal} {\bibinfo
  {journal} {arXiv:2607.22273}\ } (\bibinfo {year} {2026})}\BibitemShut
  {NoStop}%
\bibitem [{\citenamefont {Tucker}(2011)}]{Tucker}%
  \BibitemOpen
  \bibfield  {author} {\bibinfo {author} {\bibfnamefont {W.}~\bibnamefont
  {Tucker}},\ }\href@noop {} {\emph {\bibinfo {title} {Validated Numerics: A
  Short Introduction to Rigorous Computations}}}\ (\bibinfo  {publisher}
  {University Press},\ \bibinfo {address} {Princeton},\ \bibinfo {year}
  {2011})\BibitemShut {NoStop}%
\bibitem [{\citenamefont {Weihrauch}(2000)}]{Weihrauch}%
  \BibitemOpen
  \bibfield  {author} {\bibinfo {author} {\bibfnamefont {K.}~\bibnamefont
  {Weihrauch}},\ }\href@noop {} {\emph {\bibinfo {title} {Computable
  Analysis}}}\ (\bibinfo  {publisher} {Springer},\ \bibinfo {address}
  {Berlin},\ \bibinfo {year} {2000})\BibitemShut {NoStop}%
\bibitem [{\citenamefont {Carvalho}\ and\ \citenamefont
  {Braga}(2017)}]{CarvalhoBraga17}%
  \BibitemOpen
  \bibfield  {author} {\bibinfo {author} {\bibfnamefont {F.~S.}\ \bibnamefont
  {Carvalho}}\ and\ \bibinfo {author} {\bibfnamefont {J.~P.}\ \bibnamefont
  {Braga}},\ }\href {https://doi.org/10.21577/0100-4042.20170125} {\bibfield
  {journal} {\bibinfo  {journal} {Quim. Nova}\ }\textbf {\bibinfo {volume}
  {40}},\ \bibinfo {pages} {1259} (\bibinfo {year} {2017})}\BibitemShut
  {NoStop}%
\bibitem [{\citenamefont {Frankowski}\ and\ \citenamefont
  {Pekeris}(1966)}]{FrankowskiPekeris66}%
  \BibitemOpen
  \bibfield  {author} {\bibinfo {author} {\bibfnamefont {K.}~\bibnamefont
  {Frankowski}}\ and\ \bibinfo {author} {\bibfnamefont {C.~L.}\ \bibnamefont
  {Pekeris}},\ }\href {https://doi.org/10.1103/PhysRev.146.46} {\bibfield
  {journal} {\bibinfo  {journal} {Phys. Rev.}\ }\textbf {\bibinfo {volume}
  {146}},\ \bibinfo {pages} {46} (\bibinfo {year} {1966})}\BibitemShut
  {NoStop}%
\bibitem [{\citenamefont {Bartlett}\ \emph {et~al.}(1935)\citenamefont
  {Bartlett}, \citenamefont {Gibbons},\ and\ \citenamefont
  {Dunn}}]{BartlettDunn39}%
  \BibitemOpen
  \bibfield  {author} {\bibinfo {author} {\bibfnamefont {J.~H.}\ \bibnamefont
  {Bartlett}}, \bibinfo {author} {\bibfnamefont {J.~J.}\ \bibnamefont
  {Gibbons}},\ and\ \bibinfo {author} {\bibfnamefont {C.~G.}\ \bibnamefont
  {Dunn}},\ }\href {https://doi.org/10.1103/PhysRev.47.679} {\bibfield
  {journal} {\bibinfo  {journal} {Phys. Rev.}\ }\textbf {\bibinfo {volume}
  {47}},\ \bibinfo {pages} {679} (\bibinfo {year} {1935})}\BibitemShut
  {NoStop}%
\bibitem [{\citenamefont {Withers}(1984)}]{Withers84}%
  \BibitemOpen
  \bibfield  {author} {\bibinfo {author} {\bibfnamefont {C.~S.}\ \bibnamefont
  {Withers}},\ }\href {https://doi.org/10.1103/PhysRevA.30.1506} {\bibfield
  {journal} {\bibinfo  {journal} {Phys. Rev. A}\ }\textbf {\bibinfo {volume}
  {30}},\ \bibinfo {pages} {1506} (\bibinfo {year} {1984})}\BibitemShut
  {NoStop}%
\bibitem [{\citenamefont {Kinoshita}(1957)}]{Kinoshita57}%
  \BibitemOpen
  \bibfield  {author} {\bibinfo {author} {\bibfnamefont {T.}~\bibnamefont
  {Kinoshita}},\ }\href {https://doi.org/10.1103/PhysRev.105.1490} {\bibfield
  {journal} {\bibinfo  {journal} {Phys. Rev.}\ }\textbf {\bibinfo {volume}
  {105}},\ \bibinfo {pages} {1490} (\bibinfo {year} {1957})}\BibitemShut
  {NoStop}%
\bibitem [{\citenamefont {Wolniewicz}(1965)}]{Wolniewicz65}%
  \BibitemOpen
  \bibfield  {author} {\bibinfo {author} {\bibfnamefont {L.}~\bibnamefont
  {Wolniewicz}},\ }\href {https://doi.org/10.1063/1.1696885} {\bibfield
  {journal} {\bibinfo  {journal} {J. Chem. Phys.}\ }\textbf {\bibinfo {volume}
  {43}},\ \bibinfo {pages} {1087} (\bibinfo {year} {1965})}\BibitemShut
  {NoStop}%
\bibitem [{\citenamefont {Ko{\l}os}\ and\ \citenamefont
  {Peek}(1976)}]{KolosPeek76}%
  \BibitemOpen
  \bibfield  {author} {\bibinfo {author} {\bibfnamefont {W.}~\bibnamefont
  {Ko{\l}os}}\ and\ \bibinfo {author} {\bibfnamefont {J.~M.}\ \bibnamefont
  {Peek}},\ }\href@noop {} {\bibfield  {journal} {\bibinfo  {journal} {Chem.
  Phys.}\ }\textbf {\bibinfo {volume} {12}},\ \bibinfo {pages} {381} (\bibinfo
  {year} {1976})}\BibitemShut {NoStop}%
\bibitem [{\citenamefont {Bishop}\ and\ \citenamefont
  {Cheung}(1979)}]{BishopCheung79}%
  \BibitemOpen
  \bibfield  {author} {\bibinfo {author} {\bibfnamefont {D.~M.}\ \bibnamefont
  {Bishop}}\ and\ \bibinfo {author} {\bibfnamefont {L.~M.}\ \bibnamefont
  {Cheung}},\ }\href@noop {} {\bibfield  {journal} {\bibinfo  {journal} {J.
  Mol. Spectrosc.}\ }\textbf {\bibinfo {volume} {75}},\ \bibinfo {pages} {462}
  (\bibinfo {year} {1979})}\BibitemShut {NoStop}%
\bibitem [{\citenamefont {Cencek}\ \emph {et~al.}(1995)\citenamefont {Cencek},
  \citenamefont {Komasa},\ and\ \citenamefont
  {Rychlewski}}]{CencekKomasaRychlewski95}%
  \BibitemOpen
  \bibfield  {author} {\bibinfo {author} {\bibfnamefont {W.}~\bibnamefont
  {Cencek}}, \bibinfo {author} {\bibfnamefont {J.}~\bibnamefont {Komasa}},\
  and\ \bibinfo {author} {\bibfnamefont {J.}~\bibnamefont {Rychlewski}},\
  }\href@noop {} {\bibfield  {journal} {\bibinfo  {journal} {Chem. Phys.
  Lett.}\ }\textbf {\bibinfo {volume} {246}},\ \bibinfo {pages} {417} (\bibinfo
  {year} {1995})}\BibitemShut {NoStop}%
\end{thebibliography}%

\end{document}